\documentclass[trackchanges,twocolumn]{aastex701}
\usepackage{amsmath}

\usepackage{comment}
\newcommand{\proplo}{\stackrel{\rm LO}{\propto}}
\begin{document}
\title{Which Mechanisms Power Electromagnetic Precursors to Compact Binary Mergers?}
\author[orcid=0000-0001-6010-714X]{Tomoki Wada}
\affiliation{Frontier Research Institute for Interdisciplinary Sciences, Tohoku University, Sendai, Japan}
\affiliation{Astronomical Institute, Graduate School of Science, Tohoku University, Sendai, Japan}
\affiliation{The Hong Kong Institute for Astronomy and Astrophysics, The University of Hong Kong, Pokfulam Road, Hong Kong, China}
\affiliation{Department of Physics, The University of Hong Kong, Pokfulam Road, Hong Kong, China}
\email[show]{tomoki.wada@astr.tohoku.ac.jp}  

\author[orcid=0000-0002-9725-2524]{Bing Zhang}
\affiliation{The Hong Kong Institute for Astronomy and Astrophysics, The University of Hong Kong, Pokfulam Road, Hong Kong, China}
\affiliation{Department of Physics, The University of Hong Kong, Pokfulam Road, Hong Kong, China}
\email[show]{bzhang1@hku.hk}
\begin{abstract}
The magnetic field of a neutron star can power the electromagnetic precursors to binary neutron star and neutron star--black hole mergers by various possible mechanisms. The dominant mechanism depends not only on the luminosities of individual mechanisms but also on the conditions for their operation.
We comprehensively investigate various mechanisms proposed in the literature and 
determine which mechanisms dominate the precursor luminosity and under what conditions.
The mechanisms can be framed under the following two broad scenarios. The first scenario involves Poynting flux generated by the individual compact objects and the global merging system. For a neutron star, the Poynting luminosity originates from its magnetic dipole moment and spin-induced charge. For a spinning black hole, it originates from the Wald charge and the associated magnetic dipole moment.
The second scenario involves magnetic interactions between the compact objects. These interactions result in energy dissipation through direct-current (DC) circuits, Alfv\'en wings, flares, or magnetic reconnection.
In binary neutron stars, magnetic interactions generally dominate the precursor luminosity. Alfv\'en wings operate over a wide range of separations, while DC circuits or flares are possible near corotation. 
In neutron star--black hole binaries, the Poynting luminosity can 
dominate either when the electromotive force driving the circuit is close to zero or just before the neutron star reaches the black hole horizon.
\end{abstract}


\section{Introduction}\label{sec:intro}

Gravitational-wave detections from compact binary coalescences (CBCs) have opened a new window in multi-messenger astronomy. 
The detection of gravitational waves from the binary neutron star (NS) merger GW170817, together with its electromagnetic counterparts, GRB~170817A and AT2017gfo
\citep{LIGO2017gw,LIGO2017gwgrb,LIGO2017multi}, improved understanding of 
short gamma-ray bursts \citep{Pac1986,Goo1986,EicLiv1989,MesRee1992,NarPac1992,GolBur2017},
kilonovae and heavy elements \citep{LatSch1974,LiPac1998,Met2017,PiaDav2017,KasMet2017},
and even cosmological parameters \citep{Sch1986,LIGO2017Hubble,HotNak2019}. 
While gravitational waves from neutron star--black hole (NS--BH) mergers, GW200105 and GW200115, have been detected \citep{LIGO2021_NSBH}, no electromagnetic counterpart to such mergers has yet been confirmed \citep{AnaCou2021}.
The luminosity of the post-merger electromagnetic emission depends on the ejecta and disk masses, both of which are sensitive to the black hole spin and the binary mass ratio \citep{ShiKyu2009,KawKyu2016,FouHin2018}.
Even when the post-merger emission is faint, an electromagnetic precursor may still be observable.

Various scenarios have been proposed for these electromagnetic precursors.
Possible channels for orbital energy loss include
magnetospheric interactions and reconnection
\citep{Vie1996,Lyu2011II,PalLeh2013,PalLeh2013sup,PonPal2014,Lyu2018,WanPen2018,CriCer2019,CarShi2021,SkiKal2025,MahBel2025},
Alfv\'en wings
\citep{DreFol1965,HanLyu2001,Lyu2023,CorLai2026_I,CorLai2026},
DC circuits, including the black-hole battery
\citep{Lyu2011,McwLev2011,Pir2012,Lai2012,DorLev2016},
flares driven by the twisting of magnetic field lines
\citep{MosPhi2020,Bel2021_pre,MosPhi2022,MosPhi2023,MosPhi2023_FRB,ParSpi2026,LaiGuo2026}, Poynting flux from the magnetic dipole moment of the NS
\citep{IokTan2000,CarShi2020,WadShi2020}, and Poynting flux from charged CBCs (cCBCs)
(\citealp{Zha2016,Zha2019,Dai2019,Deng18,CheDai2021,ZhaLiu2026}).
The released energy can be converted into observable electromagnetic precursor emission via
fireball formation
\citep{MetZiv2016},
a pulsar-like mechanism
\citep{Zha2016},
relativistic particle winds and their shocks
\citep{WadShi2020,SriZra2021},
or monster shocks
\citep{KimMos2025,BenCer2026}.
\cite{DorHai2022} placed upper limits on the NS magnetic field strength using the gamma-ray flux upper limits around GW200105 and GW200115, assuming a black-hole battery and fireball model.
However, it remains unclear over what parameter range the magnetospheric interactions dominate over radiation from the charges and magnetic dipole moments of the binary components. This uncertainty motivates  a comprehensive study of these scenarios.

In this Letter, we comprehensively study various electromagnetic precursor mechanisms,  focusing on their emission powers and energy dissipation mechanisms. 
In Sec.~\ref{sec:ccbc}, we study the Poynting luminosities from the charge and magnetic dipole moment of each compact object and identify which contribution dominates at a given separation.
In Sec.~\ref{sec:unipolar}, we classify magnetospheric interactions in NS--NS and BH--NS binaries according to whether they produce DC circuits, Alfv\'en wings, flares driven by the twisting of magnetic field lines, or magnetic reconnection induced by the orbital decay.
These scenarios are compared in Sec.~\ref{sec:results}, and Sec.~\ref{sec:discussion} is devoted to the summary and discussion.

\section{Precursor model I: Poynting luminosities of cCBCs} \label{sec:ccbc}
In this section, we discuss the Poynting luminosities from a charged compact object and a stellar magnetic dipole moment, respectively. We define the Poynting luminosity as the integral of the outward Poynting flux.
Starting from the retarded solutions to Maxwell's equations, we expand the radiation fields in powers of $v/c$ without assuming a particular emission scenario. Our formulation generalizes the electric-dipole and orbital-magnetic-dipole radiation models discussed 
for cCBCs \citep{Zha2016,Zha2019,Dai2019,Deng18} and includes the Poynting flux from a stellar magnetic moment \citep{IokTan2000,WadShi2020}.

\subsection{Setup}\label{sec:setup}
We consider a binary with component masses $M_i$ and $M_j$ in a circular orbit with separation $r$ (hereafter $i\neq j$). 
For an NS--NS binary, $i$ and $j$ represent either ${\rm NS}1$ or ${\rm NS}2$, assigning ${\rm NS}1$ to the NS with the larger magnetic dipole moment. For a BH--NS binary, $i$ and $j$ are either ${\rm NS}$ or ${\rm BH}$.
We assume a common, fixed radius $R_{\rm NS}$ for NSs.
The total mass is $M=M_i+M_j$, and the orbital angular velocity is $\Omega=\sqrt{GM/r^3}$, where $G$ is the gravitational constant. We incorporate orbital decay due to gravitational-wave emission in the adiabatic approximation, 
with the separation evolving according to 
\begin{eqnarray}
    \dot{r}=-\frac{64}{5}\frac{G^3M_iM_jM}{c^5r^3},
    \label{eq:rdot}
\end{eqnarray}
where $c$ is the speed of light and a dot denotes a time derivative \citep[e.g.,][]{LandauLifshitz1975,Maggiore2008}. We define the orbital decay timescale as 
\begin{eqnarray}
t_{\rm gw} = \frac{r}{|\dot{r}|} = \frac{5c^5r^4}{64G^3M_iM_jM}\propto M^{-1}M_i^{-1}M_j^{-1}r^{4}.
\end{eqnarray}
For an NS, we denote its spin period and magnetic dipole moment by $P_{i}$ and $\mu_{i}$, respectively. The spin period is independent of the orbital angular velocity since the tidal torque cannot lead to synchronization \citep{BilCut1992}.
For a BH, we denote its dimensionless spin by $a_{\rm BH}$ and its event horizon by $r_{{\rm H}}=(GM_{\rm BH}/c^2)\left(1+\sqrt{1-a_{\rm BH}^2}\right)$.
We use the Schwarzschild radii $r_{\rm S}=2GM/c^2$ and $r_{{\rm S}, i}=2GM_i/c^2$ as length scales associated with these masses, regardless of whether the components are NSs or BHs.
In this paper, we assume that the spins of both components are aligned with the orbital angular momentum and that each magnetic dipole moment is either 
aligned or anti-aligned to the orbital angular momentum.

For the Poynting luminosity from both electric charges and magnetic dipole moments, we retain contributions through second order in the $v/c$ expansion and organize the orbital-decay corrections in powers of $(\Omega t_{\rm gw})^{-1}$ (see Appendix~\ref{sec:app_cal} for details). 
For simplicity, we obtain the total Poynting luminosity by summing the charge and magnetic-dipole luminosities of both components, neglecting interference between their radiation fields.

\subsection{Poynting luminosity from a charged compact object}\label{sec:poynting_c}
The components of NS--NS and NS--BH binaries can carry net electric charges, and their orbital motion produces a Poynting luminosity.
In the pulsar magnetosphere model \citep{GolJul1969}, the net charge of an NS is \citep{RudSut1975,Mic1982} 
\begin{eqnarray}
    Q_{i}= \frac{4\pi \mu_{i}}{3cP_i}~~~~~(i\in \{\rm NS,\,NS1,\,NS2\}).
    \label{eq:QNS}
\end{eqnarray}
A spinning BH immersed in the magnetic field of its companion NS can acquire a net charge in response to the induced electric field \citep{Wal1974,LevDor2018,Kom2022}. The maximum charge is described by the Wald charge, 
\begin{eqnarray}
    Q_{\rm W,BH}(r) = -\frac{a_{\rm BH} r^2_{\rm S,BH} B_{\rm NS}(r)}{2},
    \label{QW}
\end{eqnarray}
where $B_{\rm NS}(r)=\mu_{\rm NS}/r^3$.
In the aligned configuration considered here, the NS dipole field at the BH points opposite to the BH spin,
and so, the Wald charge is negative.
We assume that the BH attains the Wald charge in cCBCs and neglect the finite size of the BH for simplicity.
Unlike $Q_{{\rm NS}}$, $Q_{\rm W, BH}(r)$ depends on the orbital separation and therefore varies with time as the orbit decays through gravitational-wave emission.
We neglect the contribution to the Poynting luminosity from the current that supplies charge to the BH.

The Poynting luminosity from an orbiting charge, including corrections through second order in $v/c$, can be written as the sum of four terms, one of which corresponds to global magnetic-dipole radiation:
\begin{eqnarray}
L^{(Q,i)}&=&L_{\rm ED}^{(Q,i)}+L_{\rm global\, MD}^{(Q,i)}+L_{(11,{\rm rem})}^{(Q,i)}+L_{(02)}^{(Q,i)}.
\label{eq:LQX}
\end{eqnarray}
Here, $L_{\rm ED}^{(Q,i)}$ and $L_{\rm global\, MD}^{(Q,i)}$ denote the electric-dipole and global magnetic-dipole radiation terms, respectively. 
The latter arises from the time evolution of the global magnetic dipole moment of the orbital current during inspiral \citep{Zha2016}.
In the $v/c$ expansion of the radiation field, the squared zeroth-order field gives $L_{\rm ED}^{(Q,i)}$, the squared first-order field gives $L_{\rm global\, MD}^{(Q,i)}+L_{(11,{\rm rem})}^{(Q,i)}$, and the cross term between the zeroth-and second-order field gives $L_{(02)}^{(Q,i)}$ (see Eqs.~\ref{eq:app_Lqed}--\ref{eq:app_Lq02} in Appendix~\ref{sec:app_cal}). Only the contribution from the squared first-order field is further decomposed into the magnetic dipole term $L_{\rm global\, MD}^{(Q,i)}$ and the remainder $L_{(11,{\rm rem})}^{(Q,i)}$.
Although this four-term decomposition is not unique, we identify the electric- and magnetic-dipole terms using the conventions of previous studies for comparison.

\begin{figure*}[t]
    \epsscale{1.15}
    \plottwo{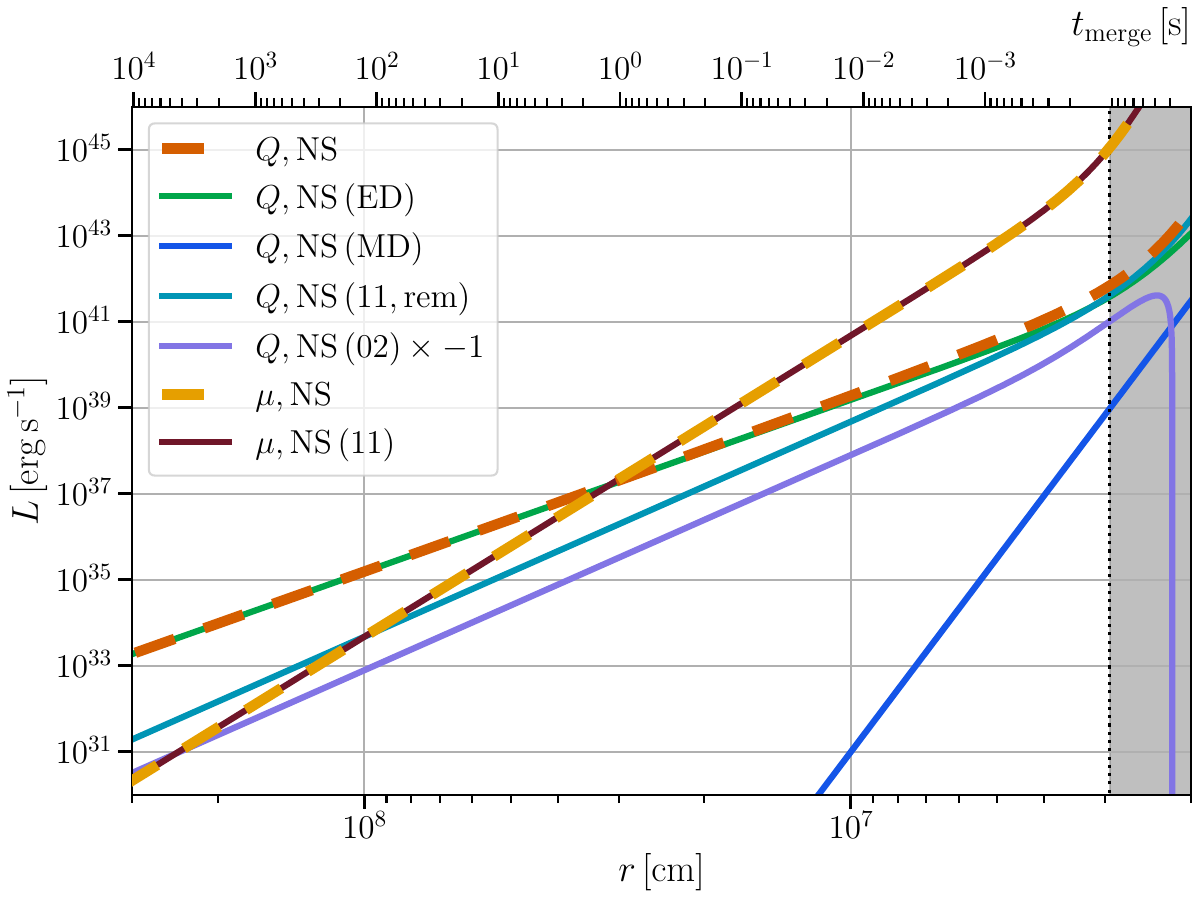}{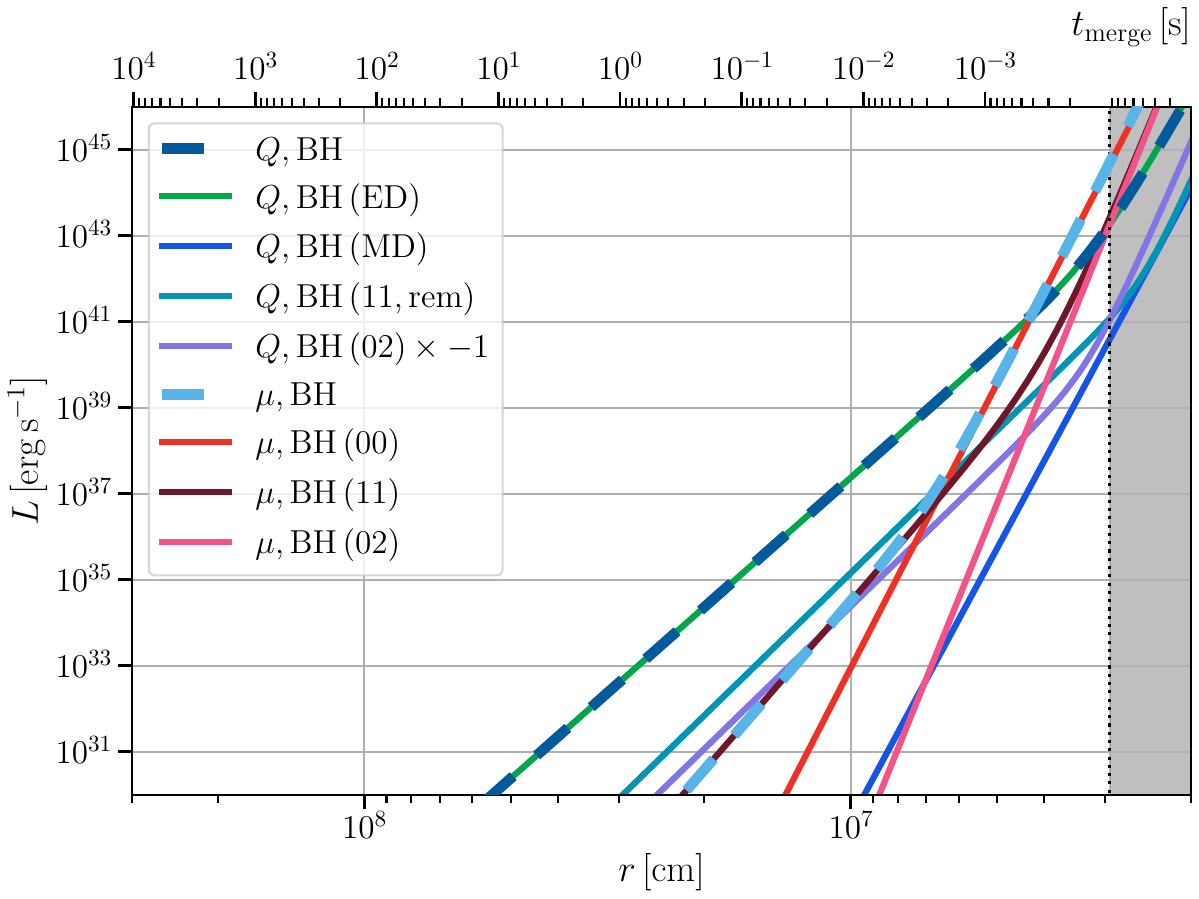}
    \caption{
    Poynting luminosities in a BH--NS binary as functions of the binary separation $r$. The adopted parameters are $\mu_{\rm NS}=4\times10^{30}\,{\rm G\,cm^3}$, $P_{\rm NS}=30\,{\rm ms}$, $M_{\rm BH}=10M_\odot$, and $a_{\rm BH}=0.95$. The upper axis shows the time to merger, $t_{\rm merge}$,  defined here as the time remaining until $r=0$. The shaded region indicates $r<r_{\rm H}+R_{\rm NS}$.
    {\it Left}: Contributions from the NS charge and magnetic dipole moment.
    Each contribution to the NS charge luminosity is shown separately 
    (solid lines; Eqs.~\ref{eq:Lqed}--\ref{eq:Lqedq} and Eqs.~\ref{eq:Lm00}--\ref{eq:Lm02}),
    and the corresponding sums are shown as dashed lines.
    The (02) component of the NS charge is multiplied by $-1$ since they are negative (Eq.~\ref{eq:Lqedq}).
    $L^{(\mu,\rm NS)}$ coincides with $L^{(\mu,\rm NS)}_{\rm (11)}$ since the other contributions vanish (Eqs.~\ref{eq:Lm00} and \ref{eq:Lm02}).
    {\it Right}: 
    Poynting luminosities associated with the BH charge and magnetic dipole moment. Each contribution to the BH charge and magnetic dipole moment is shown separately
    (solid lines; Eqs.~\ref{eq:Lqed_b}--\ref{eq:Lqedq_b} and Eqs.~\ref{eq:Lm00_b}--\ref{eq:Lm02_b}).
    The (02) component of the BH charge is multiplied by $-1$ since they are negative (Eq.~\ref{eq:Lqedq_b}).
    }
    \label{fig:Poynting_component}
\end{figure*}

\subsubsection{Charged NS case}\label{sec:cns}
The Poynting luminosity from a charged NS includes corrections due to orbital decay and higher-order contributions in the radiation-field expansion.
An order-of-magnitude estimate neglecting orbital decay due to gravitational-wave emission gives the characteristic luminosity
\begin{eqnarray}
L^{(Q,i)}_{0}&=&
    \frac{\Omega^4}{c^3}
    \left(Q_{i}\frac{M_j}{M}r\right)^2
    \propto
    \mu_{i}^{2}\, P_{i}^{-2}\, M_j^{2}\, r^{-4},
    \label{eq:LQNS0}
\end{eqnarray}
where $i\in \{\rm NS,\,NS1,\,NS2\}$ and $(Q_{i} M_jr)/M$ is the magnitude of the electric dipole moment associated with the NS charge in the center-of-mass frame. 
We hold the NS mass fixed when deriving the scaling relations. In terms of this characteristic luminosity, the four terms in Eq.~(\ref{eq:LQX}) are given below (see Appendix~\ref{sec:app_cal} for details) 
\begin{eqnarray}
L_{\rm ED}^{(Q,i)}
&=&L^{(Q,i)}_{0}\left[
\frac{2}{3}
+\frac{25}{6}(t_{\rm gw}\Omega)^{-2}
+6(t_{\rm gw}\Omega)^{-4}
\right]
\label{eq:Lqed}\\
&\proplo& \mu_{i}^{2}\, P_{i}^{-2}\, M_j^{2}\, r^{-4},\nonumber\\
L_{\rm global\, MD}^{(Q,i)}
&=&L^{(Q,i)}_{0}
\beta^2_i\left[
\frac{49}{96}
(t_{\rm gw}\Omega)^{-4}\right]
\label{eq:Lqmd}\\
&\proplo& \mu_{i}^{2}\, P_{i}^{-2}\,M M_j^{8}\, r^{-15},\nonumber\\
L_{(11,{\rm rem})}^{(Q,i)}
&=&L^{(Q,i)}_{0}
\beta_i^2
\left[
\frac{8}{5}
+\frac{111}{10}(t_{\rm gw}\Omega)^{-2}\right.
\nonumber\\
&&
\left.+\frac{1449}{160}(t_{\rm gw}\Omega)^{-4}
+\frac{96}{5}(t_{\rm gw}\Omega)^{-6}
\right]
\label{eq:Lqeq}\\
&\proplo& \mu_{i}^{2}\, P_{i}^{-2}\,M^{-1} M_j^{4}\, r^{-5},\nonumber\\
L_{(02)}^{(Q,i)}
&=&
-L^{(Q,i)}_{0}
\beta_i^2
\left[
\frac{4}{15}
+\frac{67}{15}(t_{\rm gw}\Omega)^{-2}\right.
\nonumber\\
&&
\left.
-\frac{3}{10}(t_{\rm gw}\Omega)^{-4}
-18(t_{\rm gw}\Omega)^{-6}
\right]
\label{eq:Lqedq}\\
&\proplo&\mu_{i}^{2}\, P_{i}^{-2}\,M^{-1} M_j^{4}\, r^{-5},\nonumber
\end{eqnarray}
where $\beta_i^2=r_{{\rm S},j}^2/(2rr_{\rm S})$ is the square of the NS's tangential orbital speed in units of $c$, evaluated in the center-of-mass frame.
Here, $\proplo$ denotes the parameter dependence at the leading order in $(t_{\rm gw}\Omega)^{-1}$.
The expansion parameter $(t_{\rm gw}\Omega)^{-2}$ scales as $r^{-5}$, so the corresponding corrections grow rapidly as the orbital separation decreases.

For a single charged component, our results reproduce the electric- and magnetic-dipole expression of \citet{Zha2019}, with a mass-ratio correction to the latter.
The first term in Eq.~(\ref{eq:Lqed}), $2L^{(Q,i)}_0/3$, scales as $r^{-4}$ and agrees with Eq.~(10) of \cite{Zha2019}.
The second and third terms are corrections due to orbital decay driven by gravitational-wave emission.
The magnetic-dipole luminosity in Eq.~(\ref{eq:Lqmd}) scales as $r^{-15}$ and agrees with Eq.~(17) of \cite{Zha2019} multiplied by a correction factor of $(2M_j/M)^4$.

\subsubsection{Charged BH case}\label{sec:cbh}
The Poynting luminosity from a charged BH includes additional orbital-decay corrections arising from the dependence of the Wald charge on the orbital separation. An order-of-magnitude estimate gives the characteristic luminosity
\begin{eqnarray}
    L^{(Q,{\rm BH})}_{0}&=&
    \frac{\Omega^4}{c^3}
    \left(Q_{{\rm W},BH}(r)\frac{M_{\rm NS}}{M}r\right)^2
    \propto \mu_{\rm NS}^2\, a_{\rm BH}^2\, M_{\rm BH}^4\, r^{-10}.
    \nonumber\\
    \label{eq:LQBH0}
\end{eqnarray}
In terms of this characteristic luminosity, the four terms in Eq.~(\ref{eq:LQX}) can be written as follows (see Appendix~\ref{sec:app_cal} for details):
\begin{eqnarray}
L_{\rm ED}^{(Q,{\rm BH})}
&=&
L_{0}^{(Q,{\rm BH})}
\left[
\frac{2}{3}
+\frac{25}{6}(t_{\rm gw}\Omega)^{-2}
+96(t_{\rm gw}\Omega)^{-4}
\right]\nonumber
\label{eq:Lqed_b}\\
&\proplo&\mu_{\rm NS}^2\, a_{\rm BH}^2\, M_{\rm BH}^4\, r^{-10},
\\
L^{(Q,{\rm BH})}_{\rm global\, MD}
&=&
L_{0}^{(Q,{\rm BH})}\beta_{\rm BH}^2
    \left[\frac{4225}{96}
    (t_{\rm gw}\Omega)^{-4}\right]
\label{eq:Lqmd_b}\\
&\proplo&\mu_{\rm NS}^2\, a_{\rm BH}^2\, M M_{\rm BH}^8\, r^{-21},
\nonumber\\
L_{(11,{\rm rem})}^{(Q,{\rm BH})}
&=&
L_{0}^{(Q,{\rm BH})}
\beta_{\rm BH}^2
\left[
\frac{8}{5}
+\frac{3}{10}(t_{\rm gw}\Omega)^{-2}
\right.\nonumber\\
&&
\left.
+\frac{1521}{160}(t_{\rm gw}\Omega)^{-4}
+\frac{135}{2}(t_{\rm gw}\Omega)^{-6}
\right]
\label{eq:Lqeq_b}\\
&\proplo&\mu_{\rm NS}^2\, a_{\rm BH}^2\,M^{-1} M_{\rm BH}^4\, r^{-11},
\nonumber
\end{eqnarray}
\begin{eqnarray}
L_{(02)}^{(Q,{\rm BH})}
&=&
-L_{0}^{(Q,{\rm BH})}
\beta_{\rm BH}^2
\left[
\frac{4}{15}
+\frac{13}{15}(t_{\rm gw}\Omega)^{-2}
\right.\nonumber\\
&&
\left.+\frac{243}{10}(t_{\rm gw}\Omega)^{-4}
+\frac{3072}{5}(\Omega t_{\rm gw})^{-6}
\right]
\label{eq:Lqedq_b}\\
&\proplo&\mu_{\rm NS}^2\, a_{\rm BH}^2\,M^{-1} M_{\rm BH}^4\, r^{-11}.\nonumber
\end{eqnarray}
At the zeroth order in $(t_{\rm gw}\Omega)^{-1}$, each term in the BH case has the same form as its NS counterpart when both are normalized by their characteristic luminosities. 
The separation dependence of the Wald charge modifies several orbital-decay coefficients. In particular, the coefficient of the magnetic-dipole term increases from $49/96$ in the NS case to $4225/96$ in the BH case.

Our results extend the electric- and magnetic-dipole treatment of \citet{Dai2019} by including additional terms
at the same order in $v/c$.
\cite{Dai2019} obtained an electric-dipole luminosity proportional to $r^{-15}$ (their Eq.~23).
Our electric-dipole expression in Eq.~(\ref{eq:Lqed_b}) contains three terms proportional to 
$r^{-10}$, $r^{-15}$, and $r^{-20}$. The terms proportional to $r^{-10}$ and $r^{-20}$ are neglected in \cite{Dai2019} when they derive their Eq.~(18) from Eq.~(15).
The magnetic-dipole luminosity in Eq.~(\ref{eq:Lqmd_b}) scales as $r^{-21}$ and agrees with Eq. (14) of \citet{Dai2019}.
The contributions in Eqs.~(\ref{eq:Lqeq_b}) and (\ref{eq:Lqedq_b}) 
enter at the same order in $v/c$ as the magnetic-dipole term, namely $(v/c)^2$ relative to the leading luminosity, but were not included in previous studies.

\subsection{Poynting luminosity from the magnetic dipole moment of a compact object}\label{sec:magnetic}
The orbital motion of the magnetic dipole of an NS or a charged BH also produces a Poynting flux. The spin and charge of a BH give rise to a magnetic dipole moment \citep{Wal1974,LevDor2018,Kom2022}. For a BH carrying the Wald charge, the magnitude of this magnetic dipole moment is
\begin{eqnarray}
    \mu_{\rm W,BH}(r) = \frac{a_{\rm BH}^2 r^3_{\rm S,BH} B_{\rm NS}(r)}{4}.
    \label{eq:muW}
\end{eqnarray}
The BH magnetic dipole moment points along the local NS magnetic field and is therefore anti-aligned with the NS magnetic dipole moment.

Including corrections through second order in $v/c$, we decompose the Poynting luminosity from an orbiting magnetic dipole into three contributions:
\begin{eqnarray}
L^{(\mu,i)} &=&
L^{(\mu,i)}_{(00)} +L^{(\mu,i)}_{(11)} +L^{(\mu,i)}_{(02)}.
\label{eq:Lmux}
\end{eqnarray}
$L^{(\mu,i)}_{(00)}$ 
arise from the squared zeroth-order radiation fields and is the leading order in $v/c$ expansion if it does not vanish (Sec.~\ref{sec:muns}). 
$L^{(\mu,i)}_{(11)}$ and $L^{(\mu,i)}_{(02)}$ are of higher orders in $v/c$, 
arising from the squared first-order fields and the cross term between the zeroth- and second-order radiation fields (see Eqs.~\ref{eq:app_Lmu00}--\ref{eq:app_Lmu02} in Appendix~\ref{sec:app_cal}).

\subsubsection{Magnetic moment of an NS}\label{sec:muns}
For an NS with a magnetic dipole moment that is constant in both magnitude and direction, the Poynting luminosity arises only from its orbital motion.
An order-of-magnitude estimate gives the characteristic luminosity
\begin{eqnarray}
L^{(\mu,i)}_{0} &=&
\frac{\mu_{i}^2\Omega^4}{c^3}~~~~~ i\in \{\rm NS,\,NS1,\,NS2\}
\label{eq:LmuNS0}\\
&\propto& \mu_i^2\,M^2\,r^{-6}.\nonumber
\end{eqnarray}
In terms of this characteristic luminosity, the three terms in Eq.~(\ref{eq:Lmux}) can be written as follows (see Appendix~\ref{sec:app_cal} for details):
\begin{eqnarray}
L^{(\mu,i)}_{(00)} &=& 0, 
\label{eq:Lm00}
\\
L_{(11)}^{(\mu,i)}
&=&
L^{(\mu,i)}_{0} 
\beta_i^2
\left[
\frac{4}{15}
+\frac{17}{5}(t_{\rm gw}\Omega)^{-2}
\right.\nonumber\\
& &
\left.
+\frac{483}{20}(t_{\rm gw}\Omega)^{-4}
+\frac{588}{5}(t_{\rm gw}\Omega)^{-6}
\right],
\label{eq:Lm11}\\
&\proplo&
\mu_{\rm i}^2\, M M_j^{2}\, r^{-7}
\nonumber\\
L^{(\mu,i)}_{(02)} &=& 0.
\label{eq:Lm02}
\end{eqnarray}
Both $L^{(\mu,i)}_{(00)}$ in Eq.~(\ref{eq:Lm00}) and $L^{(\mu,i)}_{(02)}$ in Eq.~(\ref{eq:Lm02}) vanish because the zeroth-order radiation field in the $v/c$ expansion is proportional to $\ddot{\mu}_{i}$, which vanishes because the NS magnetic dipole moment is constant.

Our expression recovers the leading-order Poynting luminosity of an orbiting NS magnetic dipole and includes additional corrections due to orbital decay. The first term in Eq.~(\ref{eq:Lm11}), which scales as $r^{-7}$, agrees with the luminosity in Eq.~(12) of \cite{IokTan2000} and with the leading term in $v/c$ expansion of the luminosity in Eq.~(37) of \cite{WadShi2020}.
The higher-order terms in $(\Omega t_{\rm gw})^{-1}$ arise from orbital decay driven by gravitational-wave emission and are distinct from relativistic corrections at higher orders in $v/c$ \citep{WadShi2020}.

\subsubsection{Magnetic moment of a BH}\label{sec:mubh}
Unlike the NS magnetic dipole moment, the BH magnetic dipole moment varies in magnitude as the orbit decays. Both this variation and the orbital motion of the dipole contribute to the radiation. We define the characteristic luminosity scale as
\begin{eqnarray}
L^{(\mu,{\rm BH})}_{0} &=&
\frac{\mu_{\rm W,BH}(r)^2\Omega^4}{c^3}
\propto \mu_{\rm NS}^2a_{\rm BH}^4\,M^2M_{\rm BH}^6\,r^{-12}.
\label{eq:LmuBH0}
\end{eqnarray}
In terms of this characteristic luminosity, the three terms in Eq.~(\ref{eq:Lmux}) can be written as follows (see Appendix~\ref{sec:app_cal} for details):
\begin{eqnarray}
L_{(00)}^{(\mu,{\rm BH})}
&=&
L^{(\mu,{\rm BH})}_{0}
\,294(t_{\rm gw}\Omega)^{-4}
\label{eq:Lm00_b}\\
&\proplo&\mu_{\rm NS}^2\, a_{\rm BH}^4\, M^4 M_{\rm BH}^{10}\, r^{-22},
\nonumber\\
L_{(11)}^{(\mu,{\rm BH})}
&=&
L^{(\mu,{\rm BH})}_{0}
\beta_{\rm BH}^2
\left[
\frac{4}{15}
+13(t_{\rm gw}\Omega)^{-2}\right.
\nonumber\\
&&\left.
+\frac{5199}{10}(t_{\rm gw}\Omega)^{-4}
+11040(t_{\rm gw}\Omega)^{-6}
\right]
\label{eq:Lm11_b}\\
&\proplo& \mu_{\rm NS}^2a_{\rm BH}^4\,MM_{\rm BH}^6\,r^{-13},
\nonumber\\
L_{(02)}^{(\mu,{\rm BH})}
&=&
L^{(\mu,{\rm BH})}_{0}\beta_{\rm BH}^2
\left[11466\,
(t_{\rm gw}\Omega)^{-6}\right]
\label{eq:Lm02_b}\\
&\proplo&\mu_{\rm NS}^2a_{\rm BH}^4\,M^4M_{\rm BH}^{12}\,r^{-28}.\nonumber
\end{eqnarray}

Equations~(\ref{eq:Lm00_b})--(\ref{eq:Lm02_b}) include both the radiation from the time-varying BH magnetic dipole moment considered by \citet{Dai2019} and 
a contribution from its orbital motion.
The luminosity in Eq.~(\ref{eq:Lm00_b}) arises from the variation of $\mu_{\rm W,BH}$ as the orbit decays. It scales as $r^{-22}$ and agrees with Eq.~(13) of \cite{Dai2019}. The first term in Eq.~(\ref{eq:Lm11_b}), which scales as $r^{-13}$, 
has the same form as the leading orbital contribution derived by \cite{IokTan2000} and \cite{WadShi2020}, with an additional dependence on $r$ through $\mu_{\rm W,BH}(r)$. Although the contribution in Eq.~(\ref{eq:Lm11_b}) can dominate the Poynting luminosity from the BH magnetic dipole moment, previous cCBC studies did not include it.

Figure~\ref{fig:Poynting_component} shows the individual Poynting luminosity components as functions of orbital separation in an NS--BH binary. 
The left panel shows the contributions from the NS components.
At large separations, $L^{(Q,{\rm NS})}$ dominates the Poynting flux and scales approximately as $r^{-4}$ (Eqs.\ref{eq:LQNS0} and \ref{eq:Lqed}), while $L^{(\mu,{\rm NS})}$ dominates at small separations and scalse approximately as $r^{-7}$ (Eqs.\ref{eq:LmuNS0} and \ref{eq:Lm11}).
Equating these leading terms of $L^{(Q,{\rm NS})}_{\rm ED}$ and $L^{(\mu,{\rm NS})}_{(11)}$ gives the orbital angular velocity at the transition, $\Omega\simeq(\sqrt{10}/3)(2\pi/P_{\rm NS})$. The corresponding orbital separation is 
$r\simeq[9GM P_{\rm NS}^2/(40\pi^2)]^{1/3}\sim 300\,{\rm km}$ for the adopted parameters.

The right panel of Fig.~\ref{fig:Poynting_component} shows the BH contributions.
As in the NS case, the dominant contribution shifts from $L^{(Q,{\rm BH})}$ to $L^{(\mu,{\rm BH})}$ as the separation decreases. 
Within $L^{(\mu,{\rm BH})}$, the contribution from the time variation of $\mu_{\rm W,BH}(r)$ overtakes that from the orbital motion of the dipole at small separation, giving the $r^{-22}$ scaling of \citet{Dai2019}. Equating the leading orbital term in $L_{(11)}^{(\mu,{\rm BH})}$ (Eq.~\ref{eq:Lm11_b}) with $L_{(00)}^{(\mu,{\rm BH})}$ (Eq.~\ref{eq:Lm00_b}) gives the approximate transition condition $\beta_{\rm BH}\simeq21\sqrt{5/2}\,(t_{\rm gw}\Omega)^{-2}$, corresponding to 
$r\simeq 3.4(r_{\rm S}^3r_{\rm S,BH}^4r_{\rm S,NS}^2)^{1/9}\sim 70\,{\rm km}$ for the adopted parameters in Figure~\ref{fig:Poynting_component}.
By comparing Eqs.~(\ref{eq:Lqed_b}) and (\ref{eq:Lm00_b}), the transition from charge-dominated to magnetic-dipole-dominated emission occurs at
$r\simeq1.9(ar_{\rm S}^2 r_{\rm S,BH}^3 r_{\rm S,NS})^{1/6}\sim 40\,{\rm km}$ for the same parameters.
In general, except for the BH magnetic dipole contribution, either $L_{\rm ED}^{(Q,{\rm X})}$ or $L_{(11)}^{(\mu,{\rm X})}$ dominates over a wide range of parameters. 
Hereafter, we show only the total Poynting luminosity.

\section{Precursor model II: Unipolar induction, Alfv\'en wings, and flares}\label{sec:unipolar}

\begin{deluxetable}{ccccccc}
\tablecaption{Interaction regimes and corresponding power estimates
\label{tab:scenario}}
\tablehead{
\colhead{(i) $B_{\rm p}(r)>B_{\rm c}$} &
\colhead{(ii) $t_{\rm Alf}<t_{\rm slip}$}&
\colhead{(iii) $\zeta_\phi<1$ } &
\colhead{$\vec{\mu}_p$ and $\vec{\mu}_b$ } &
\colhead{Scenario}&
\colhead{Power (NS--NS)}&
\colhead{Power (BH--NS)}
}
\startdata
$\checkmark$  & $\checkmark$ &$\checkmark$ &--& Steady circuit (s)&
--&
Eq.~(\ref{eq:EdotDC})\\
$\checkmark$  & $\checkmark$ &$\times$ &-- &Quasi-cyclic circuit (s)&
Eq.~(\ref{eq:Edotzeta1})&--\\
$\checkmark$  & $\times$ &$\checkmark/\times$ &--& Alfv\'en wing (s)&
Eq.~(\ref{eq:Edotalf})&Eq.~(\ref{eq:Edotalf})\\
$\times$  & $\checkmark$ &$\checkmark$ &--& Steady circuit (m)&
--&
Eq.~(\ref{eq:EdotDCm})\\
$\times$  & $\checkmark$ &$\times$ &Aligned& Quasi-cyclic circuit (m)&
Eq.~(\ref{eq:Edotzeta1m})&--\\
$\times$  & $\checkmark$ &$\times$ &Anti-aligned& Quasi-episodic flares (m)&
Eq.~(\ref{eq:Edotqpf})&--\\
$\times$  & $\times$ &$\checkmark/\times$ &--& Alfv\'en wing (m)&
Eq.~(\ref{eq:Edotalfm})&Eq.~(\ref{eq:Edotalfm})\\
$\times$  & $\checkmark/\times$ &$\checkmark/\times$ &
Anti-aligned&
Reconnection (m)&
Eq.~(\ref{eq:Edotrec})&Eq.~(\ref{eq:Edotrec})
\enddata
\tablecomments{Conditions (i)--(iii) correspond to
Eqs.~(\ref{eq:cond_B}), (\ref{eq:cond_t}), and (\ref{eq:cond_zeta}),
respectively. The labels (s) and (m) denote the star and magnetosphere
cases, respectively.
Two scenarios can co-exist only if one of them is reconnection (mag.).}
\end{deluxetable}

The motion of the companion relative to the magnetic field of the primary induces an electromotive force that can drive a DC circuit \citep{GolLyn1969,McwLev2011,Pir2012,Lai2012,DorLev2016}. 
A steady DC circuit through the companion can form only under 
certain conditions (Sec~\ref{sec:condition}). If these conditions are not met, the interaction may carry energy away or dissipate it through other mechanisms.
We give the power estimates for each scenario in Sec.~\ref{sec:power} and apply them to NS--NS and BH--NS binaries in Secs.~\ref{sec:uinsns} and \ref{sec:uibhns}, respectively.
Throughout this section, we refer to the NS1 (the NS with a stronger magnetic moment) in an NS--NS binary or the NS in a BH--NS binary as the primary and to its companion as the companion. We use the subscripts ${\rm p}$ and ${\rm c}$ for 
$({\rm p,c})=({\rm NS1, NS2})$ for an NS--NS binary and 
$({\rm p,c})=({\rm NS, BH})$ for a BH--NS binary.
$\omega_p$ represents the spin angular velocity of the primary.

\subsection{Conditions for a steady DC circuit and other interaction regimes}\label{sec:condition}

A steady DC circuit through the companion requires three conditions:
(i) the primary’s magnetic field must exceed the companion’s own field at the companion’s surface;
(ii) the round-trip Alfvén travel time must be shorter than the time for the battery to slip across the flux tube \citep{GolLyn1969}; and
(iii) the current-induced toroidal field must remain weaker than the background poloidal field \citep{Lai2012}.
The energy dissipation scenario depends on these three conditions.

Condition (i) requires the primary’s magnetic field to dominate at the companion’s surface. 
For an NS--NS binary, this condition gives
\begin{eqnarray}
B_{\rm p}(r)= \frac{\mu_{\rm p}}{r^3}>\frac{\mu_{\rm c}}{R_{\rm NS}^3},
  \label{eq:cond_B}
\end{eqnarray}
which requires $r<R_{\rm NS}/\lambda$, where $\lambda = (\mu_{\rm c}/\mu_{\rm p})^{1/3}$. The DC circuit is  realized inside this radius. Similarly, for a BH--NS binary, the magnetic field associated with the Wald charge should be weaker than the primary's magnetic field at the BH horizon. If the BH carries the full Wald charge, condition (i) numerically reduces to
$|a|<0.97$, which is satisfied over a wide range of BH spins.

Condition (ii) requires the companion to remain within the same flux tube until the reflected Alfvén disturbance returns \citep{GolLyn1969,Lai2012}.
In terms of the round-trip Alfv\'en time $t_{\rm Alf}$ and the slippage time $t_{\rm slip}$, this requires
\begin{eqnarray}
t_{\rm Alf}\simeq \frac{2r}{v_{\rm Alf}}< \frac{R_{\rm c/m}}{r|\Omega-\omega_{\rm F}|}=t_{\rm slip},
\label{eq:cond_t}
\end{eqnarray}
where $v_{\rm Alf}$ is the Alfv\'en speed and $\omega_{\rm F}$ is the angular velocity of the flux tube. $R_{\rm c/m}$ is the companion's radius if condition (i) holds, or the typical size of the companion's magnetosphere if it fails (see also Eq.~\ref{eq:Rm}). We assume $\Omega_F=\omega_{\rm p}$ for simplicity. 
For $v_{\rm Alf}\sim c$, this condition becomes
\begin{eqnarray}
4.1\left(\frac{M}{2M_{\rm NS}}\right)^{1/2}
r_{,7}^{1/2}
R_{{\rm c/m},6}^{-1}
\left|1-\frac{\omega_p}{\Omega}\right|
< 1.
\label{eq:cond_t_val}
\end{eqnarray}
For the fiducial values above, this condition is satisfied only if 
$|1-\omega_p/\Omega|$ is less than about $0.25$.

Condition (iii) limits the twist that a flux tube can sustain while the DC circuit remains closed.
The current flowing along the field lines generates a toroidal magnetic field. 
Following \citet{Lai2012}, we define the ratio of the toroidal field strength to the background poloidal field strength at $R_{\rm c/m} $ as
\begin{eqnarray}
 \zeta_{\phi}=\left|\frac{B_{\phi+}}{B_{\rm p}(r)}\right|,
 \label{eq:cond_zeta}
\end{eqnarray}
where $B_{\phi+}$ is the induced toroidal magnetic field.
A steady closed DC circuit requires $\zeta_\phi\lesssim1$ \citep{GolLyn1969,Lai2012}, which sets an upper limit on the circuit power.

Table~\ref{tab:scenario} summarizes the conditions, the corresponding interaction regimes, and their power estimates.
When condition (i) holds, three cases are possible.
\textit{Steady circuit (star):} If both (ii) and (iii) hold, energy is dissipated in a steady DC circuit \citep[e.g.,][]{McwLev2011,Lai2012}.
\textit{Quasi-cyclic circuit (star):} If only condition (iii) fails, the circuit becomes quasi-cyclic \citep{Lai2012}. When the magnetic pressure of the current-induced toroidal field becomes comparable to that of the poloidal magnetic field, the flux tube inflates and opens. Reconnection between the inflated field lines reduces the toroidal field and restores the circuit.
\textit{Alfv\'en wings (star):} If (ii) fails, regardless of whether (iii) holds, the magnetic disturbance produced by the companion propagates as Alfv\'en waves symmetrically above and below the orbital plane, forming `Alfv\'en wings' \citep{DreFol1965,Lai2012}.

When condition (i) fails, energy is extracted through the interaction between the two magnetospheres.
\textit{Steady circuit (mag.):} If both conditions (ii) and (iii) hold, a steady current is driven by an electromotive force induced in the companion’s magnetosphere rather than at the companion's surface \citep{PalLeh2013sup,PonPal2014}.
\textit{Quasi-cyclic circuit (mag.):} If (ii) holds, (iii) fails, and the magnetic moments are parallel, the circuit becomes quasi-cyclic.
\textit{Quasi-episodic flares (mag.):} If condition (ii) holds, (iii) fails, and the magnetic moments are antiparallel, orbital motion twists the field lines connecting the two stars, and the stored magnetic energy is released in quasi-episodic flares \citep{MosPhi2020,LaiGuo2026}.
\textit{Alfv\'en wings (mag.):} If (ii) fails, regardless of whether (iii) holds, the companion's magnetosphere perturbs the primary's magnetic field, producing Alfv\'en wings \citep{LaiGuo2026}. Because the companion’s own magnetic field is non-negligible, its magnetosphere perturbs the primary’s field over a larger region than in the star case.
\textit{Reconnection (mag.):} Regardless of conditions (ii) and (iii), magnetic reconnection induced by the orbital decay occurs if the magnetic dipole moments are anti-aligned. This reconnection can co-exist with other magnetospheric scenarios since this reconnection is induced by the orbital decay, not by the orbital azimuthal motion. 
Reconnection driven by the orbital azimuthal motion is already included in the quasi-cyclic circuits and quasi-episodic flares.

\subsection{Powers for each scenario}\label{sec:power}
\textit{Steady circuit (star):} 
The motion of the companion relative to the magnetic field of the primary produces an electromotive force of ${\mathcal V}=2R_{\rm c} |v_{\rm rel,eff}| B_{\rm p}(r)/c$, where $v_{\rm rel,eff}$ is the 
effective relative velocity of the stars:
\begin{eqnarray}
    v_{\rm rel,eff} =
    \begin{cases}
        r(\Omega-\omega_p) & \text{(NS--NS)}, \\
        r(\Omega-\omega_p)+\dfrac{ac}{4\sqrt{2}} & \text{(BH--NS)}.
    \end{cases}
    \label{eq:vrel}
\end{eqnarray}
We also define the orbital relative velocity of the companion as $ v_{\rm rel}=r(\Omega-\omega_p)$.
For BH--NS, the effective relative velocity includes the effect of spin, $ac/(4\sqrt{2})$, normalized to reproduce the Blandford--Znajek power in the absence of the orbital contribution to the electromotive force \citep{McwLev2011,DorLev2016}.
The electromotive force drives a current along the flux tube. 
For a circuit with total resistance $\mathcal R_{\rm tot}$, the current is ${\mathcal I}={\mathcal V}/{\mathcal R}_{\rm tot}$. 
$\mathcal R_{\rm tot}$ includes contributions from both bianry components. We denote the contribution from an NS by $\mathcal R_{\rm NS}$, and that from a BH by $\mathcal R_{\rm BH}\simeq4\pi/c$ \citep{ThornePriceMacdonald1986}.\footnote{
The possible contribution from the magnetosphere around the NS, BH, or binary can be included in ${\mathcal R}_{\rm NS}$ as in \cite{DorLev2016}.}
For a BH--NS binary, the total power dissipated in a circuit is ${\mathcal R}_{\rm tot}{\mathcal I}^2$. The BH absorbs  ${\mathcal R}_{\rm BH}{\mathcal I}^2$ \citep[e.g.,][]{ParWil1998}, and the remaining power, ${\mathcal R}_{\rm NS}{\mathcal I}^2$, can power the electromagnetic precursor \citep{DorLev2016}. 
To express the dissipated power available to the electromagnetic precursor, we define ${\mathcal R}_{\rm out}$, which equals ${\mathcal R}_{\rm NS}$ for a BH--NS binary or $2{\mathcal R}_{\rm NS}$ for an NS--NS binary. 

Accounting for both circuits, one above and one below the equatorial plane, we obtain the following expression for the power dissipated in $\mathcal R_{\rm out}$ \citep{Lai2012,DorLev2016}:
\begin{eqnarray}
    \dot{E}_{\rm DC} 
    &=&2\frac{\mathcal R_{\rm out}}{\mathcal R_{\rm tot}} {\mathcal I}{\mathcal V}
    = 8\frac{\mathcal R_{\rm out}}{\mathcal R_{\rm tot}^2}\frac{R_{\rm c}^2\mu_{\rm p}^2v_{\rm rel,eff}^2}{c^2r^6}    
    \label{eq:EdotDC}\\
    &\propto&\mu_p^2R_{\rm c}^2v_{\rm rel,eff}^2r^{-6}.\nonumber
\end{eqnarray}
For a BH--NS binary, Since $\mu_{\rm p}$ and $R_c$ do not depend on $r$, $\dot{E}_{\rm DC}$ scales as $v_{\rm rel,eff}^2r^{-6}$.
When orbital motion dominates $v_{\rm rel,eff}$ (orbit-dominated; $r\Omega\gg r\omega_p, ac/(4\sqrt{2})$), $|v_{\rm rel,eff}|$ is proportional to $r\Omega\propto r^{-1/2}$, giving $\dot{E}_{\rm DC} \propto r^{-7}.$ 
When the NS spin dominates it (NS spin-dominated; $r\omega_p\gg r\Omega, ac/(4\sqrt{2})$), 
$|v_{\rm rel,eff}|\propto r\omega_p\propto r$, giving 
$\dot{E}_{\rm DC} \propto r^{-4}.$ 
When the BH spin dominates it (BH spin-dominated; $ac/(4\sqrt{2})\gg r\Omega, r\omega_p$), 
$|v_{\rm rel,eff}|\propto ac\propto r^0$, giving 
$\dot{E}_{\rm DC} \propto r^{-6}$.
The uncertainty in $\mathcal R_{\rm NS}$ will be discussed in Secs.~\ref{sec:uinsns} and \ref{sec:uibhns}.

\textit{Quasi-cyclic circuit (star):} 
The circuit current $\mathcal I$ generates a toroidal field that twists the flux tube.
From Amp\`ere's law, \citet{Lai2012} estimated the toroidal field strength as $|B_{\phi+}|\simeq 8|{\mathcal I}|/(cR_{\rm c})$ just above the companion star. Thus, 
if a steady circuit were realized, the magnitude of the twist  $\zeta_\phi$ would be
\begin{eqnarray}
\zeta_\phi\simeq\frac{16|v_{\rm rel,eff}|}{c^2\mathcal R_{\rm tot}}.
\label{eq:zeta}
\end{eqnarray}

The power dissipated in the DC circuit can be expressed in terms of $\zeta_\phi$.
Expressing the current in terms of the twist gives 
$|{\mathcal I}|\simeq cR_{\rm c}B_p(r)\zeta_\phi/8$.
The total power supplied to the two circuits is $2{\mathcal V}{\mathcal I}$.
Multiplying the total power by $\mathcal R_{\rm out}/\mathcal R_{\rm tot}$ gives the power dissipated in $\mathcal R_{\rm out}$ (see Eq.~\ref{eq:EdotDC}),\footnote{
\cite{Lai2012} derived this expression without the factor $\mathcal R_{\rm out}/\mathcal R_{\rm tot}$ from the magnetic torque on the companion. The torque is proportional to $B_{\phi+}B_p(r)$, which accounts for the linear dependence of the dissipated power on $\zeta_{\phi}$.}
\begin{equation}
    \dot{E}_{\rm DC}
    \simeq \zeta_\phi
    \frac{\mathcal R_{\rm out}}{\mathcal R_{\rm tot}}
    \frac{\mu_{\rm p}^2 R_{\rm c}^2 |v_{\rm rel,eff}|}{2r^6}.
    \label{eq:EdotDCzeta}
\end{equation}
Once $\zeta_\phi$ reaches order unity, the toroidal magnetic pressure becomes comparable to the poloidal magnetic pressure, and the flux tube opens. Reconnection can then restore the circuit. Repeated opening and reconnection allow the circuit to operate quasi-cyclically.
Setting $\zeta_\phi\sim1$ in Eq.~(\ref{eq:EdotDCzeta}) gives an estimate of the upper limit on the power dissipation in $\mathcal R_{\rm out}$ before the flux tube opens \citep{Lai2012}
\begin{eqnarray}
    \dot{E}_{\rm QCDC}
    &=&\dot{E}_{\rm DC}|_{\zeta_\phi=1}
    =\frac{\mathcal R_{\rm out}}{\mathcal R_{\rm tot}}
    \frac{\mu_{\rm p}^2 R_{\rm c}^2 |v_{\rm rel,eff}|}{2r^6}
    \label{eq:Edotzeta1}\\
    &\propto&\mu_p^2R_{\rm c}^2|v_{\rm rel,eff}|r^{-6}.\nonumber
\end{eqnarray}
For an NS--NS binary, $\mu_{\rm p}$ and $R_{\rm c}$ do not depend on $r$, and the corresponding scalings are 
$r^{-13/2}$ 
(orbit-dominated, $|v_{\rm rel,eff}|\propto r^{-1/2}$) and 
$r^{-5}$ 
(NS spin-dominated, $|v_{\rm rel,eff}|\propto r$) (see Eq.~\ref{eq:vrel}).
If Alfvén wings form after the flux tube opens at $\zeta_\phi\gtrsim1$, their estimated power $\dot{E}_{\rm Alf}$ is smaller than $\dot E_{\rm QCDC}$ for $|v_{\rm rel}|<v_{\rm Alf}$ (see below). So, Eq.~(\ref{eq:Edotzeta1}) provides an upper limit for this scenario.

\textit{Alfv\'en wings (star):} If the companion leaves the original flux tube before the Alfvén wave completes its round trip, the primary's response cannot reach the companion along that tube, and the steady DC circuit approximation breaks down \citep{GolLyn1969,Lai2012}. As a result, the disturbance generated by the companion's orbital motion will propagate outwards as Alfv\'en waves. 
In this case, the Alfv\'en waves with an energy density 
$\delta B_{\rm Alf}^2/(4\pi)\sim B_p(r)^2v_{\rm rel}^2/(4\pi v_{\rm Alf}^2)$.
carry energy away from the equatorial plane in upward and downward directions at the  Alfv\'en speed $v_{\rm A}$, 
each through an area $\pi R_{\rm c}^2$. The resulting power is \citep{Lai2012}
\begin{eqnarray}
\dot{E}_{\rm Alf}&\sim& \frac{\delta B_{\rm Alf}^2}{4\pi}\times v_{\rm Alf}\times2\pi R_{\rm c}^2
\sim \frac{\mu_{\rm p}^2R_{\rm c}^2v_{\rm rel}^2}{2r^6v_{\rm Alf}}
\label{eq:Edotalf}
\\
&\propto&\mu_p^2R_{\rm c}^2v_{\rm rel}^2r^{-6}.\nonumber
\end{eqnarray}
For fixed $v_{\rm Alf}$, the corresponding scalings are $r^{-7}$ (orbit-dominated;  $|v_{\rm rel}|\propto r^{-1/2}$) and $r^{-4}$ (NS spin-dominated; $|v_{\rm rel}|\propto r$).

\textit{Steady circuit (mag.):} If the magnetic field of the companion is comparable to that of the primary, the interaction between magnetic fields should be taken into account.
The location of the magnetopause is estimated by equating the two dipole field strengths at a distance $R_{\rm m}$ from the companion toward the primary. This gives
\begin{eqnarray}
\frac{R_{\rm m}}{r} 
= \frac{\lambda}{1+\lambda}.
\label{eq:Rm}
\end{eqnarray}
For a steady circuit, the electromotive force could be induced across a distance of $2R_{\rm m}$, giving the dissipated power \citep{PalLeh2013sup,PonPal2014}
\begin{eqnarray}
    \dot{E}_{\rm DC,m} &=& 8\frac{\mathcal R_{\rm out}}{\mathcal R_{\rm tot}^2}\frac{R_{\rm m}^2\mu_{\rm p}^2v_{\rm rel,eff}^2}{c^2r^6}
    \label{eq:EdotDCm}\\
    &\propto&
    \mu_{\rm p}^{4/3}\mu_{\rm c}^{2/3}(1+\lambda)^{-2}\, v_{\rm rel,eff}^2\, r^{-4}.\nonumber
\end{eqnarray}
For BH--NS binaries with $\lambda\ll 1$, 
$1+\lambda\sim 1$ and $\mu_{\rm c}\propto r^{-3}$ (Eq.~\ref{eq:muW}) result in the same scaling, $v_{\rm rel,eff}^2r^{-6}$, as in Eq.~(\ref{eq:EdotDC}).

\textit{Quasi-cyclic circuit (mag.):} As in the star case, if $\zeta_\phi$ becomes larger than unity under condition (ii), the circuit becomes quasi-cyclic. However, whether quasi-cyclic activity dominates energy dissipation depends on the relative orientation of the magnetic dipole moments.
If the magnetic dipole moments are aligned, there are no field lines that link the binary, and the circuit without linked field lines can provide a mechanism for energy dissipation. 
Replacing $R_{\rm c}$ with $R_{\rm m}$ in Eq.~(\ref{eq:Edotzeta1}) gives the corresponding upper-limit estimate for the dissipated power.
\begin{eqnarray}
    \dot{E}_{\rm QCDC,m}
    &\simeq&
    \frac{\mu_{\rm p}^2 R_{\rm m}^2 |v_{\rm rel,eff}|}{2r^6}
    \label{eq:Edotzeta1m}\\
    &\propto&\mu_{\rm p}^{4/3}\mu_{\rm c}^{2/3}(1+\lambda)^{-2}\, |v_{\rm rel,eff}|\, r^{-4}.
    \nonumber
\end{eqnarray}
For NS--NS binaries with $\lambda\ll1$, both $\mu_{\rm p}$ and $\mu_{\rm c}$ are constant,
and the scalings are $r^{-9/2}$ (orbit-dominated; $|v_{\rm rel,eff}|\propto r^{-1/2}$) and $r^{-3}$ (NS spin-dominated; $|v_{\rm rel,eff}|\propto r$). 

\textit{Quasi-episodic flares (mag.):} 
If the magnetic dipole moments are anti-aligned, quasi-episodic flares resulting from the twisting of linked magnetic field lines can be the dominant energy dissipation mechanism \citep{LaiGuo2026}.
As in the quasi-cyclic circuit discussed above, the magnetic field lines twist, open, and reconnect repeatedly. If the companion is magnetized, the linked magnetic field can efficiently store magnetic energy, enhancing the flare energy. 
In this case, the time-averaged energy dissipation rate is enhanced by a factor of $f_\Phi$ relative to the rate given by  Eq.~(\ref{eq:Edotzeta1m}) \citep[see][for details of the NS--NS binary case]{LaiGuo2026}
\begin{eqnarray}
    \dot{E}_{\rm QEF,m}
    &=&\frac{f_\Phi\mu_{\rm p}^2 R_{\rm m}^2 |v_{\rm rel,eff}|}{2r^6},
    \label{eq:Edotqpf}\\
    &\propto&\mu_{\rm p}^{4/3}\mu_{\rm c}^{2/3}(1+\lambda)^{-2}f_\Phi|v_{\rm rel,eff}|r^{-4},
    \nonumber
\end{eqnarray}
where
\begin{eqnarray}
f_{\Phi} =\frac{\Phi_L}{\pi R_m^2B_p(r)},
\end{eqnarray}
and $\Phi_L$ is the magnetic flux linking the two stars (see Fig.~1 and the appendices of \citealp{LaiGuo2026}). 
For anti-aligned dipoles, \cite{LaiGuo2026} derived
\begin{eqnarray}
f_\Phi = \frac{2(1+\lambda)^3}{\pi\lambda^2}\left[(1+\lambda^2)E(m)-(1-\lambda)^2K(m)\right],
\label{eq:fphi}
\end{eqnarray}
where  $m = 4\lambda/(1+\lambda)^2$, and $K(x)$ and $E(x)$ are the complete elliptic integrals of the first and second kind, respectively.
This parameter $f_\Phi$ represents the increase in the effective interaction area of the companion due to the linked field.
Since $f_\Phi$, $\mu_{\rm p}$, and $\mu_{\rm c}$ are constant for NS--NS binaries, the $r$ dependence is the same as Eq.~(\ref{eq:Edotzeta1m}).
Since $f_\Phi$ ranges from 3 to $32/\pi$ as $\lambda$ increases from zero to unity \citep{LaiGuo2026}, the average luminosity of quasi-episodic flares is larger than that of the quasi-cyclic circuit (mag.).
$f_\Phi$ depends on the inclination of the magnetic dipole moment in general and equals zero for aligned magnetic dipole moments. 

\textit{Alfv\'en wings (mag.):} When both conditions (i) and (ii) fail, Alfv\'en wings can be generated by companion's magnetosphere. For the luminosity, $R_{\rm m}$ can replace $R_{\rm c}$ in Eq.~(\ref{eq:Edotalf}), and the energy dissipation rate is \citep{LaiGuo2026}
\begin{eqnarray}
\dot{E}_{\rm Alf,m}&\sim& \frac{\mu_{\rm p}^2R_{\rm m}^2v_{\rm rel}^2}{2r^6v_{\rm Alf}}
    \left(1+\alpha f_\Phi\right)\label{eq:Edotalfm}\\
    &\propto&\mu_{\rm p}^{4/3}\mu_{\rm c}^{2/3}(1+\lambda)^{-2}(1+\alpha f_\Phi)v_{\rm rel}^2r^{-4}.
    \nonumber
\end{eqnarray}
Here, the linked magnetic field enhances the Alfv\'en-wing power by a factor of $1+\alpha f_\Phi$. The companion’s motion bends the linked magnetic field lines, increasing the power carried by the Alfvén wings. \citet{CorLai2026} studied this amplification and obtain $\alpha=1.7$ based on numerical simulations. For NS--NS binaries, the scalings are $r^{-5}$ (orbit-dominated; $|v_{\rm rel}|\propto r^{-1/2}$) and $r^{-2}$ (NS spin-dominated; $|v_{\rm rel}|\propto r$).
For BH--NS binaries with $\lambda\ll1$, they are $r^{-7}$ and $r^{-4}$, respectively.

\textit{Reconnection (mag.)}:
For anti-aligned magnetic dipole moments, orbital decay can also drive magnetic reconnection by bringing oppositely directed fields into contact \citep{WanPen2018}.
At a distance $R_{\rm m}$ away from the companion toward the primary, the two dipole fields point in opposite directions with the same strength,
$\mu_{\rm c}R_{\rm m}^{-3}=\mu_{\rm p}(1+\lambda)^3r^{-3}$.
We assume that magnetic reconnection occurs in a disk-like region 
that has an area $\pi R_{\rm m}^2$ and is perpendicular to the line joining the compact objects. We also assume that, as the region moves inward, the magnetic energy in the volume swept out is dissipated via reconnection.
The volume swept out per unit time is $\pi R_{\rm m}^2|\dot{R}_{\rm m}|$, and the energy dissipation rate is 
\begin{eqnarray}
\dot{E}_{\rm rec} &\sim& \frac{\mu_{\rm p}^2(1+\lambda)^4\lambda^2}{8r^4}
\left|\left[\frac{\lambda}{1+\lambda}+\frac{r}{(1+\lambda)^2}\frac{d\lambda}{dr}\right]\dot{r}\right|
\label{eq:Edotrec}\\
&\propto&\mu_{\rm p}^{4/3}\mu_{\rm c}^{2/3}
(1+\lambda)^4\,|\dot{R}_{\rm m}|\,r^{-4}.
\nonumber
\end{eqnarray}
For NS--NS binaries, $d\lambda/dr=0$ and $\dot{E}_{\rm rec}$ scales as $r^{-7}$ (Eq.~\ref{eq:rdot}). For BH--NS binaries with $\lambda \ll 1$, $\dot{E}_{\rm rec}$ scales as $r^{-11}$ (Eq.~\ref{eq:muW}).
In this reconnection model, the magnetic energy at a distance $R_{\rm m}$ from the companion is released on the orbital decay timescale. Magnetic reconnection on the orbital timescale, $\Omega^{-1}$, is already incorporated into both the circuit and flare models discussed above.

\begin{figure*}[!t]
    \epsscale{1.15}
    \plottwo{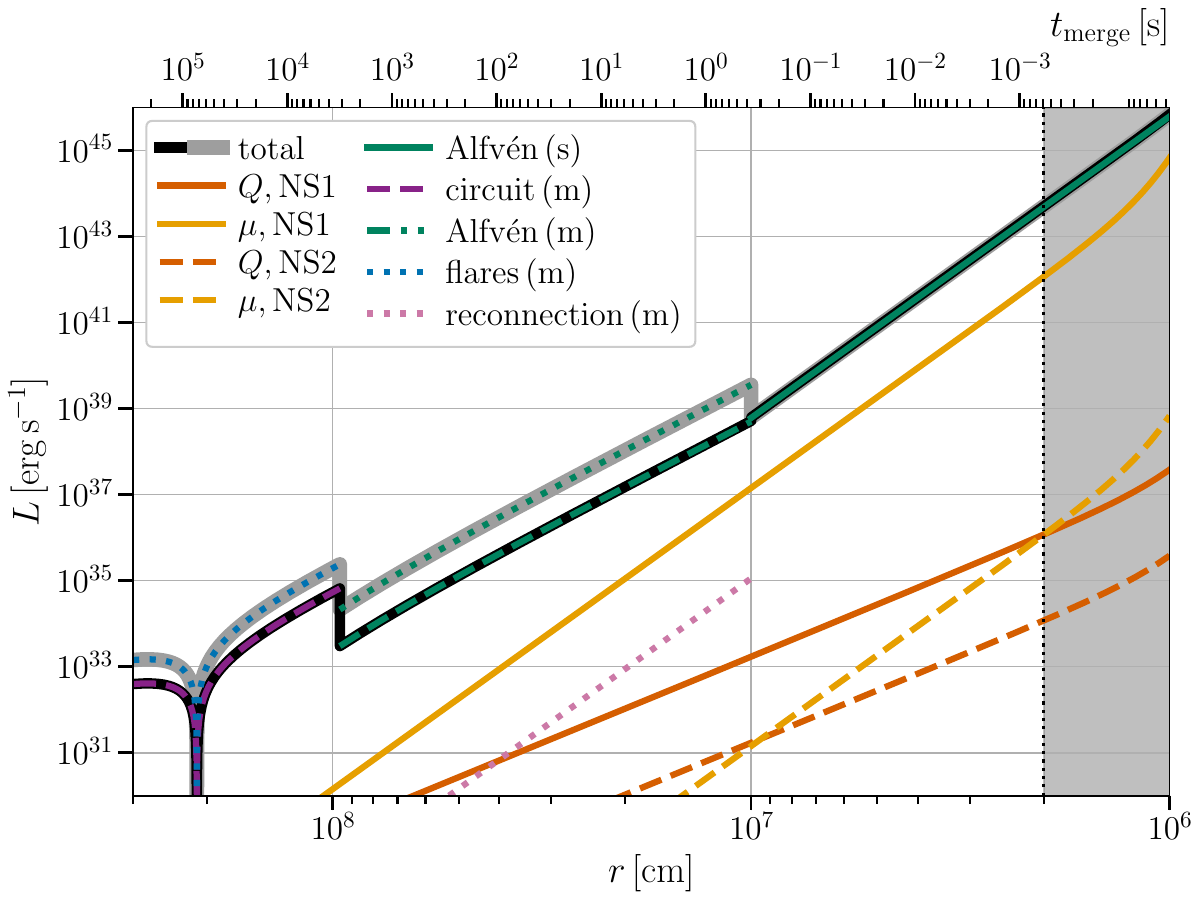}{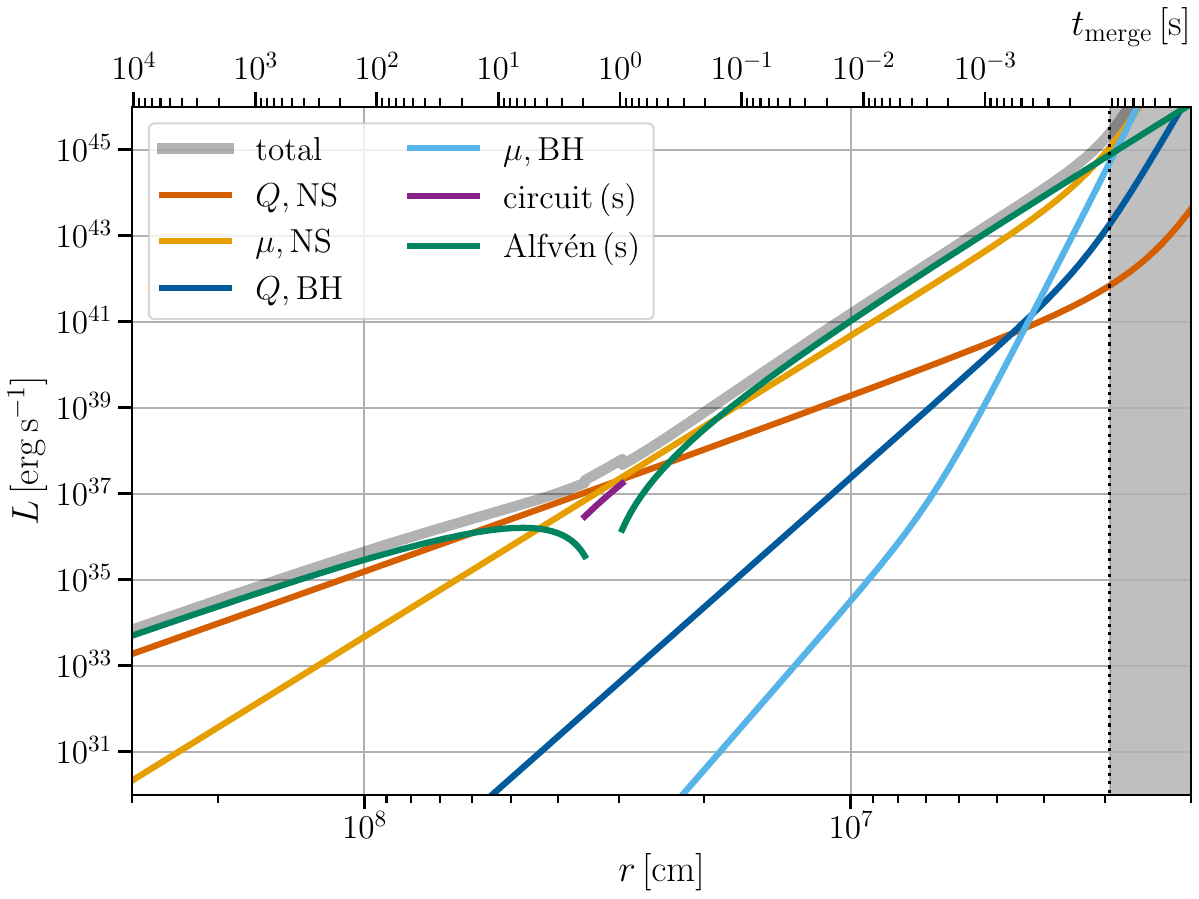}
    \caption{
    Precursor luminosities as functions of the binary separation $r$.
    \textit{Left (NS--NS)}:  
    The adopted parameters are $B_{\rm NS1}=10^{12}\,{\rm G}$, $P_{\rm NS1}=1\,{\rm s}$, $B_{\rm NS2}=10^{9}\,{\rm G}$, and $P_{\rm NS2}=10\,{\rm ms}$.
    The black and gray solid curves show the total luminosities for parallel and anti-parallel magnetic moments, respectively. 
    For the Poynting luminosities, solid and dashed curves denote NS1 and NS2, respectively. The labels (s) and (m) denote interactions of the star and magnetosphere, respectively. For (m), dashed and dotted curves denote parallel and anti-parallel magnetic moments, respectively.    
    \textit{Right (BH--NS)}: 
    The adopted parameters are the same as in Fig.~\ref{fig:Poynting_component}. 
    }
    \label{fig:Poynting_sum}
\end{figure*}

\subsection{NS--NS case}\label{sec:uinsns}
For NS--NS binaries, uncertainty in ${\mathcal R}_{\rm NS}$ limits the accuracy of the steady-circuit power estimate. 
The steady-circuit expression for $\dot{E}_{\rm DC}$ or $\dot{E}_{\rm DC,m}$ formally diverges as $\mathcal R_{\rm tot}$ approaches zero. \citet{Pir2012} considered the low-resistance regime for NS--NS binaries. However, for sufficiently small $\mathcal R_{\rm tot}= 2\mathcal R_{\rm NS}$, the current becomes large enough to violate condition (iii) as discussed in \cite{Lai2012}.  
For NS--NS binaries, we therefore assume that the steady-circuit solution would violate condition (iii), resulting in the quasi-periodic circuit. We adopt Eqs.~(\ref{eq:Edotzeta1}) and (\ref{eq:Edotzeta1m}) as upper limits on the power dissipated by the quasi-cyclic circuits in the stellar and magnetospheric cases, respectively, and Eq.~(\ref{eq:Edotqpf}) for quasi-episodic flares. For Alfv\'en wings, we adopt Eq.~(\ref{eq:Edotalf}) if condition (i) holds and Eq.~(\ref{eq:Edotalfm}) otherwise.
The reconnection (mag.) occurs if condition (i) does not holds and the magnetic dipole moments are anti-aligned. The energy dissipation rate is given by Eq.(\ref{eq:Edotrec}).

\subsection{BH--NS case}\label{sec:uibhns}
For BH--NS binaries, the horizon resistance ${\mathcal R}_{\rm BH}=4\pi/c$ allows us to estimate an upper limit on the steady circuit power even though ${\mathcal R}_{\rm NS}$ is uncertain. Even in the magnetosphere case, we assume that the circuit closes along the BH horizon, with the horizon resistance in series with the NS resistance, so that $\mathcal R_{\rm tot}=\mathcal R_{\rm BH}+\mathcal R_{\rm NS}$. Setting ${\mathcal R_{\rm out}}/{\mathcal R_{\rm tot}^2}$ to $c/(16\pi)$ gives the maximum power dissipated in ${\mathcal R_{\rm out}}$ for both the star and magnetospheric steady circuits because ${\mathcal R_{\rm NS}}/{\mathcal R_{\rm tot}^2=}{\mathcal R_{\rm NS}}/({\mathcal R}_{\rm NS}+{\mathcal R}_{\rm BH})^2\leq(4{\mathcal R}_{\rm BH})^{-1}$. Thus, we can use Eq.~(\ref{eq:EdotDC}) and Eq.~(\ref{eq:EdotDCm}) with ${\mathcal R_{\rm out}}/{\mathcal R_{\rm tot}^2}=c/(16\pi)$ for the upper limit on the energy dissipation for the steady circuit (star) and (mag.) cases, respectively.

Quasi-cyclic circuit or quasi-episodic flares do not form in BH--NS binaries.
Condition (iii) requires $\left|r(\Omega-\omega_{\rm p})/c+a/(4\sqrt{2})\right|<(\pi/4)(1+\mathcal R_{\rm NS}/\mathcal R_{\rm BH})$ (see Eq.~\ref{eq:zeta}). 
If condition (ii) holds, then $r|\Omega-\omega_{\rm p}|/c<(1/2)(v_{\rm Alf}/c)(R_{\rm c/m}/r)\leq 1/2$ since $v_{\rm Alf}\leq c$ and $R_{\rm c/m}\leq r$.
Combining this bound with $|a|\leq1$, the left-hand side of condition (iii) is below $1/2+1/(4\sqrt{2})$ and less than $\pi/4$. Thus, condition (ii) implies condition (iii), or equivalently, violation of condition (iii) implies violation of condition (ii).
Therefore, neither quasi-cyclic circuits (star or mag.) nor quasi-episodic flares (mag.) occur in our BH--NS model. When condition (iii) is violated, the system enters the Alfv\'en-wing regime. For Alfv\'en wing, we adopt Eqs.~(\ref{eq:Edotalf}) if condition (i) holds and (\ref{eq:Edotalfm}) otherwise.
Since the magnetic dipole moments of the BH and NS are anti-aligned (Sec.~\ref{sec:magnetic}), the magnetic reconnection occur if condition (i) does not met in BH--NS binaries.

\section{Comparison of precursor models} \label{sec:results}

\begin{deluxetable}{lcll}
\tablecaption{Power estimates and parameter dependence of precursor models
\label{tab:power}}
\tablehead{
\colhead{Scenario}&
\colhead{Equation}&
\colhead{Parameter dependence}&
\colhead{Caveats}
}
\startdata
NS charge (ED) & (\ref{eq:LQNS0}), (\ref{eq:Lqed}) & 
$\mu_{\rm NS}^{2}\, P_{\rm NS}^{-2}\, M_j^{2}\, r^{-4}$ & 
--\\
NS charge (MD) & (\ref{eq:LQNS0}), (\ref{eq:Lqmd}) & 
$\mu_{\rm NS}^{2}\, P_{\rm NS}^{-2}\, M M_j^{8}\, r^{-15}$  & 
Requires orbital decay\\
NS charge (11,rem)  & (\ref{eq:LQNS0}), (\ref{eq:Lqeq}) & 
$\mu_{\rm NS}^{2}\, P_{\rm NS}^{-2}\, M^{-1} M_j^{4}\, r^{-5}$  & 
--\\
NS charge (02)  & (\ref{eq:LQNS0}), (\ref{eq:Lqedq}) & 
$-\mu_{\rm NS}^{2}\, P_{\rm NS}^{-2}\, M^{-1} M_j^{4}\, r^{-5}$  & 
Negative cross term\\
NS magnetic dipole (11) & (\ref{eq:LmuNS0}), (\ref{eq:Lm11}) & 
$\mu_{\rm NS}^2\, M M_j^{2}\, r^{-7}$ & 
--\\
BH charge (ED) & (\ref{eq:LQBH0}), (\ref{eq:Lqed_b}) & 
$\mu_{\rm NS}^2\, a_{\rm BH}^2\, M_{\rm BH}^4\, r^{-10}$ & 
--\\
BH charge (MD) & (\ref{eq:LQBH0}), (\ref{eq:Lqmd_b}) & 
$\mu_{\rm NS}^2\, a_{\rm BH}^2\, M M_{\rm BH}^8\, r^{-21}$ & 
Requires orbital decay\\
BH charge (11,rem) & (\ref{eq:LQBH0}), (\ref{eq:Lqeq_b}) & 
$\mu_{\rm NS}^2\, a_{\rm BH}^2\, M^{-1} M_{\rm BH}^4\, r^{-11}$ & 
--\\
BH charge (02) & (\ref{eq:LQBH0}), (\ref{eq:Lqedq_b}) & 
$-\mu_{\rm NS}^2\, a_{\rm BH}^2\, M^{-1} M_{\rm BH}^4\, r^{-11}$ & 
Negative cross term\\
BH magnetic dipole (00) & (\ref{eq:LmuBH0}), (\ref{eq:Lm00_b}) & 
$\mu_{\rm NS}^2\, a_{\rm BH}^4\, M^4 M_{\rm BH}^{10}\, r^{-22}$ & 
Requires orbital decay\\
BH magnetic dipole (11) & (\ref{eq:LmuBH0}), (\ref{eq:Lm11_b}) & 
$\mu_{\rm NS}^2\, a_{\rm BH}^4\, M M_{\rm BH}^6\,  r^{-13}$ & 
--\\
BH magnetic dipole (02) & (\ref{eq:LmuBH0}), (\ref{eq:Lm02_b}) & 
$\mu_{\rm NS}^2\, a_{\rm BH}^4\, M^4 M_{\rm BH}^{12}\,  r^{-28}$ & 
Requires orbital decay\\
\hline
Steady circuit (s)& (\ref{eq:EdotDC})&
$\mu_{\rm NS}^2\, M M_{\rm BH}^2\, \tilde{v}_{\rm rel,eff}^2\,r^{-7}$& 
BH--NS, upper limit \\
Quasi-cyclic circuit (s)& (\ref{eq:Edotzeta1})&
$\mu_{\rm p}^2\, \tilde{v}_{\rm rel,eff}\, r^{-13/2}$&
NS--NS, upper limit\\
Alfv\'en wing (s)& (\ref{eq:Edotalf})&
$\begin{cases}
\mu_{\rm p}^2\, \tilde{v}_{\rm rel}^2\, r^{-7}\\
\mu_{\rm NS}^2\, M M_{\rm BH}^2\, \tilde{v}_{\rm rel}^2\, r^{-7}\\
\end{cases}$&
--\\
Steady circuit (m)&(\ref{eq:EdotDCm})&
$\mu_{\rm NS}^2\, a_{\rm BH}^{4/3}\,  M M_{\rm BH}^2\, \tilde{v}_{\rm rel,eff}^2\, r^{-7}$ &
BH--NS, upper limit\\
Quasi-cyclic circuit (m)&(\ref{eq:Edotzeta1m})&
$\mu_{\rm p}^{4/3}\mu_{\rm c}^{2/3}\, \tilde{v}_{\rm rel,eff}\, r^{-9/2}$
&Aligned NS--NS, upper limit\\
Quasi-episodic flares (m)&(\ref{eq:Edotqpf})&
$\mu_{\rm p}^{4/3}\mu_{\rm c}^{2/3}\, \tilde{v}_{\rm rel,eff}f_{\Phi}\, r^{-9/2}$
&Anti-aligned NS--NS, time-averaged power\\
Alfv\'en wing (m)&(\ref{eq:Edotalfm})&
$\begin{cases}
\mu_{\rm p}^{4/3}\mu_{\rm c}^{2/3}\, \tilde{v}_{\rm rel}^2(1+\alpha f_{\Phi})\, r^{-5}\\
\mu_{\rm NS}^{2}\, a_{\rm BH}^{4/3}\, MM_{\rm BH}^2\, \tilde{v}_{\rm rel}^2(1+\alpha f_{\Phi})\,r^{-7}
\end{cases}
$
&$f_\Phi=0$ for aligned dipoles\\
Reconnection (m)&(\ref{eq:Edotrec})&
$\begin{cases}
\mu_{\rm p}\mu_{\rm c}\,r^{-7}\\
\mu_{\rm NS}^2\, a_{\rm BH}^{8/3}\, M_{\rm BH}^5M\, r^{-11}
\end{cases}$
&Anti-aligned dipoles, driven by orbital decay
\enddata
\tablecomments{
In this table, $\tilde{v}_{\rm rel}$ and $\tilde{v}_{\rm rel,eff}$ represent $|v_{\rm rel}/(r\Omega)|$ and $|v_{\rm rel,eff}/(r\Omega)|$, respectively. 
It equals 1 for the orbit-dominated case, scales as $P_{\rm p}^{-1}M^{-1/2}r^{3/2}$ for the NS spin-dominated case, and scales as $a_{\rm BH}M^{-1/2}r^{3/2}$ for the BH spin-dominated case (Eq.~\ref{eq:vrel}).
For NS charge and NS magnetic dipole, $j$ denotes the companion.
Where two expressions are given, the upper and lower expressions represent the parameter dependence for NS--NS and BH--NS binaries, respectively.
For each Poynting luminosity listed, we show the leading nonzero term in the $(t_{\rm gw}\Omega)^{-1}$ expansion.
We assume constant $M_{\rm NS}$, $R_{\rm NS}$, and $v_{\rm Alf}$ and ignore explicit powers of $(1+\lambda)$ and $1+\sqrt{1-a_{\rm BH}^2}$.
}
\end{deluxetable}

We present a comprehensive comparison of the precursor models for NS--NS binaries (Sec.~\ref{sec:rnsns}) and BH--NS binaries (Sec.~\ref{sec:rbhns}), including the parameter dependence of their predicted luminosities.
In short, the interaction component described in Sec.~\ref{sec:unipolar} dominates the total luminosity in most NS--NS binaries. In contrast, the Poynting luminosities contribute to the total luminosity in some BH--NS binaries, especially for short spin periods and just before the contact. In this section, we refer to the luminosity associated with the energy dissipation discussed in Sec.~\ref{sec:unipolar} as the ``interaction'' component and denote it by $L_{\rm int}$. 

The dependencies of these powers on the input parameters are summarized in Table~\ref{tab:power}. For the Poynting luminosities, the separation dependences vary widely, from $r^{-4}$ to $r^{-21}$. 
For the interaction luminosities in orbit-dominated cases,
seven out of eleven expressions scales as $r^{-6.5}$ or $r^{-7}$ and three scales as $r^{-4.5}$ or $r^{-5}$. The latter arise from the factor $R_{\rm m}^2\propto r^2$ in magnetospheric cases in NS--NS binaries.

\subsection{NS--NS binaries}\label{sec:rnsns}

\begin{figure*}[t]
    \epsscale{1.16}
    \plotone{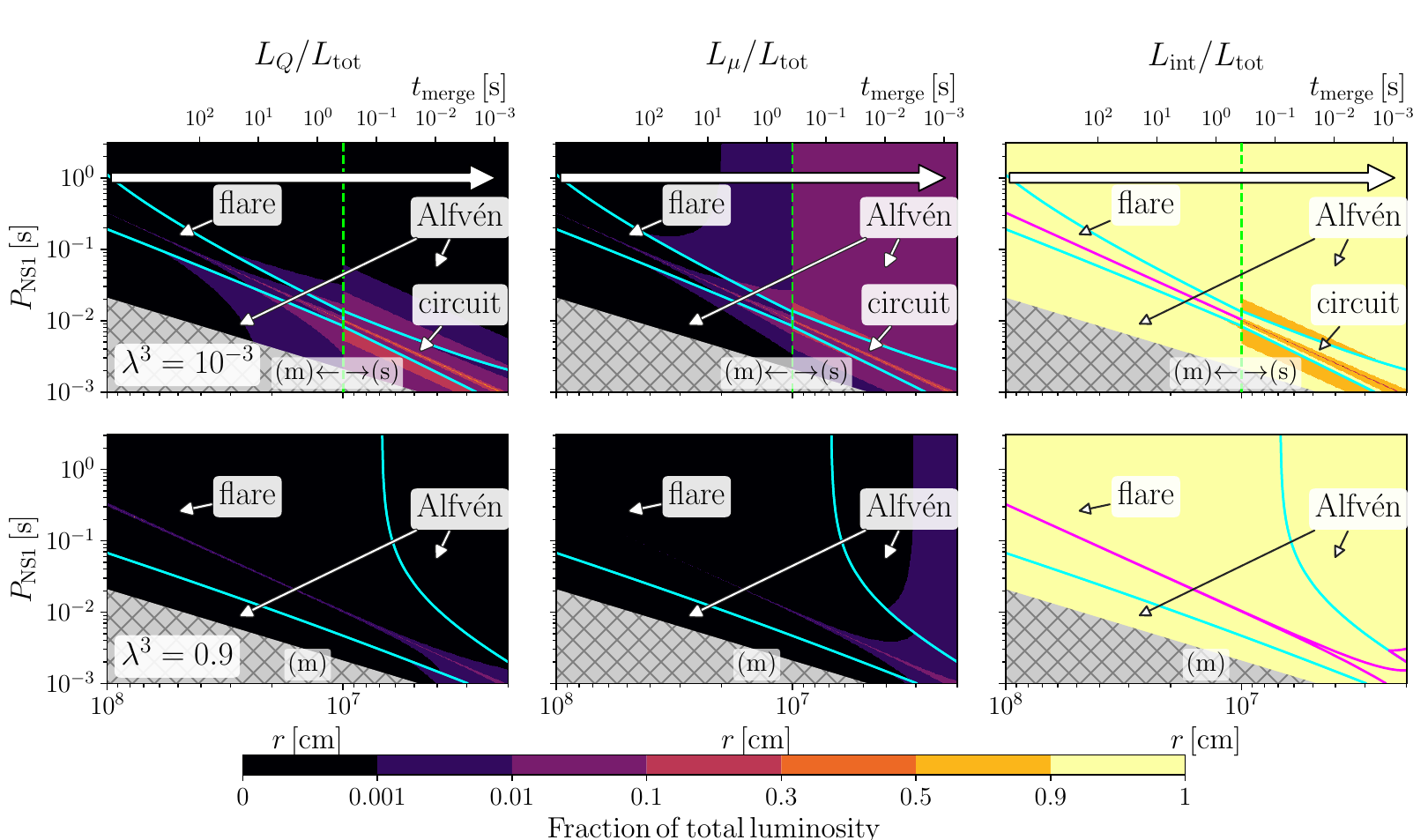}
    \caption{Fractional contributions to the total luminosity of an NS--NS binary with anti-aligned magnetic moments, shown as functions of the binary separation $r$ and the spin period of the NS1 (primary).
    Adopted $B_{\rm NS1}$, $P_{\rm NS2}$ are the same as in Fig.~\ref{fig:Poynting_sum}.
    From left to right, the color scale shows $L_Q/L_{\rm tot}$, $L_\mu/L_{\rm tot}$, and $L_{\rm int}/L_{\rm tot}$. The upper and lower rows correspond to $\lambda^3=\mu_{\rm NS2}/\mu_{\rm NS1}=10^{-3}$ and $0.9$, respectively. The cyan curves mark the boundaries between the labeled interaction regimes. 
    The magenta curves mark the boundaries of the regions in which the contribution from the reconnection exceeds 10\% of the interaction luminosity. The magenta curves appear to coincide along the corotation line, and in the bottom row, they separate within the region where $P_{NS1}\lesssim10\,\mathrm{ms}$ and $r\lesssim7\times10^{7}\,\mathrm{cm}$.
    In the upper row, the vertical green dashed line represents the radius inner which condition (i) holds. The magnetospheric (m) regime lies to its left and the star (s) regime to its right.
    The hatched region indicates where the companion lies outside the light cylinder of the primary ($r>R_{\rm LC}$). Our estimates of the magnetic interaction luminosities are not applicable in this regime.
    The white arrow in the upper panel represents the orbital evolution in the left panel of Fig.~\ref{fig:Poynting_sum}.}
    \label{fig:nsns_para}
\end{figure*}

The left panel of Fig.~\ref{fig:Poynting_sum} shows the radial dependence of the luminosities for an NS--NS binary.
For the binary, the interaction component dominates the total luminosity over the range of orbital separations shown. 

In the anti-aligned case (the gray line and dotted lines), as the orbital separation decreases, the interaction proceeds from quasi-episodic flares (mag.) to Alfv\'en wing (mag.) and then to Alfv\'en wing (star).
At $r\gtrsim 10^8\,{\rm cm}$, $t_{\rm Alf}<t_{\rm slip}$ because of the small relative velocity $v_{\rm rel}$ near corotaion ($\Omega \sim \omega_{\rm p}$). The estimated interaction luminosity drops at the transition from the quasi-episodic flares (mag.; Eq.~\ref{eq:Edotqpf}) to the Alfv\'en wings (mag.; Eq.~\ref{eq:Edotalfm}). 
This drop reflects the different rates at which the two mechanisms draw energy from the relative motion.
At a given separation, the mean flare power scales as $B_{\phi+}^2|v_{\rm rel}|\sim B_{\rm p}(r)^2|v_{\rm rel}|$, where $\zeta_\phi\sim 1$ is assumed, while the Alfv\'en-wing power scales as $(\delta B)^2v_{\rm Alf}\sim  B_{\rm p}(r)^2|v_{\rm rel}|^2/v_{\rm Alf}$ (Sec.~\ref{sec:power}). Neglecting the order unity factor $(1+\alpha f_{\rm \Phi})/f_{\rm \Phi}$, the Alfv\'en wings carry only a fraction $\sim |v_{\rm rel}/v_{\rm Alf}|$ of the mean flare power.
The jump at $r\sim 10^7\,{\rm cm}$ occurs at the transition from the Alfv\'en wings (mag.; Eq.~\ref{eq:Edotalfm}) to the Alfv\'en wings (star; Eq.~\ref{eq:Edotalf}).
$f_{\Phi}$ remains constant and nonzero until the transition (Eq.~\ref{eq:fphi}). Once condition (i) is satisfied at $r\sim 10^7\,{\rm cm}$, the linked magnetic flux vanishes, causing the jump in the estimated luminosity.
The contribution from the reconnection (mag.) induced by the orbital decay is negligibly small for these parameters.

In the aligned case (black solid line and dashed lines), a circuit (mag.) forms instead of the quasi-episodic flares because there is no linked field ($f_{\Phi}=0$). The jump from the circuit (mag.; Eq.~\ref{eq:Edotzeta1m}) to the Alfv\'en wing (mag.; Eq.~\ref{eq:Edotalfm}) has the same origin as the corresponding jump in the anti-aligned case, apart from the factor involving $f_\Phi$. Since there are no linked field lines, the light curve does not jump at the transition from the Alfv\'en wing (mag.; Eq.~\ref{eq:Edotalfm}) to the Alfv\'en wing (star; Eq.~\ref{eq:Edotalf}). For the NS--NS binary, the contribution from the Poynting luminosities is not significant at any separation, except around the corotation.

Figure~\ref{fig:nsns_para} shows fractions of the total luminosities contributed by the charge ($L_{Q}$), the magnetic dipole moment ($L_{\mu}$), and the interaction ($L_{\rm int}$) components for NS--NS binaries with anti-aligned magnetic dipole moments. An NS--NS binary with a fixed spin period evolves horizontally from left to right (white arrow in the upper panel). Over most of the parameter space shown, the interaction component dominates. In the region near corotation ($\Omega\sim \omega_p$), condition (ii) is satisfied (between two cyan lines; see Eq~\ref{eq:cond_t_val}), and the interaction takes the form of quasi-episodic flares (mag.) or a quasi-cyclic circuit (star), depending on condition (i) (green dashed line; see also Tab.~\ref{tab:scenario}). This range broadens with increasing $\lambda^3=(\mu_{\rm NS2}/\mu_{\rm NS1} =\mu_{\rm c}/\mu_{\rm p})$ since 
the increase in $R_{\rm m}$ makes condition (ii) easily to satisfy (Eqs.~\ref{eq:cond_t_val} and \ref{eq:Rm}).
Over a wide range of parameters, except in a region where $v_{\rm rel,eff}\simeq0$ and $L_{\rm int}\simeq0$, the contribution from each Poynting luminosity is less than 30\% of the total luminosity. 
The relative contributions to the bolometric luminosity depend on the photon emission efficiencies, which may differ among the scenarios.

\subsection{BH--NS binaries}\label{sec:rbhns}

\begin{figure*}[t]
    \epsscale{1.16}
    \plotone{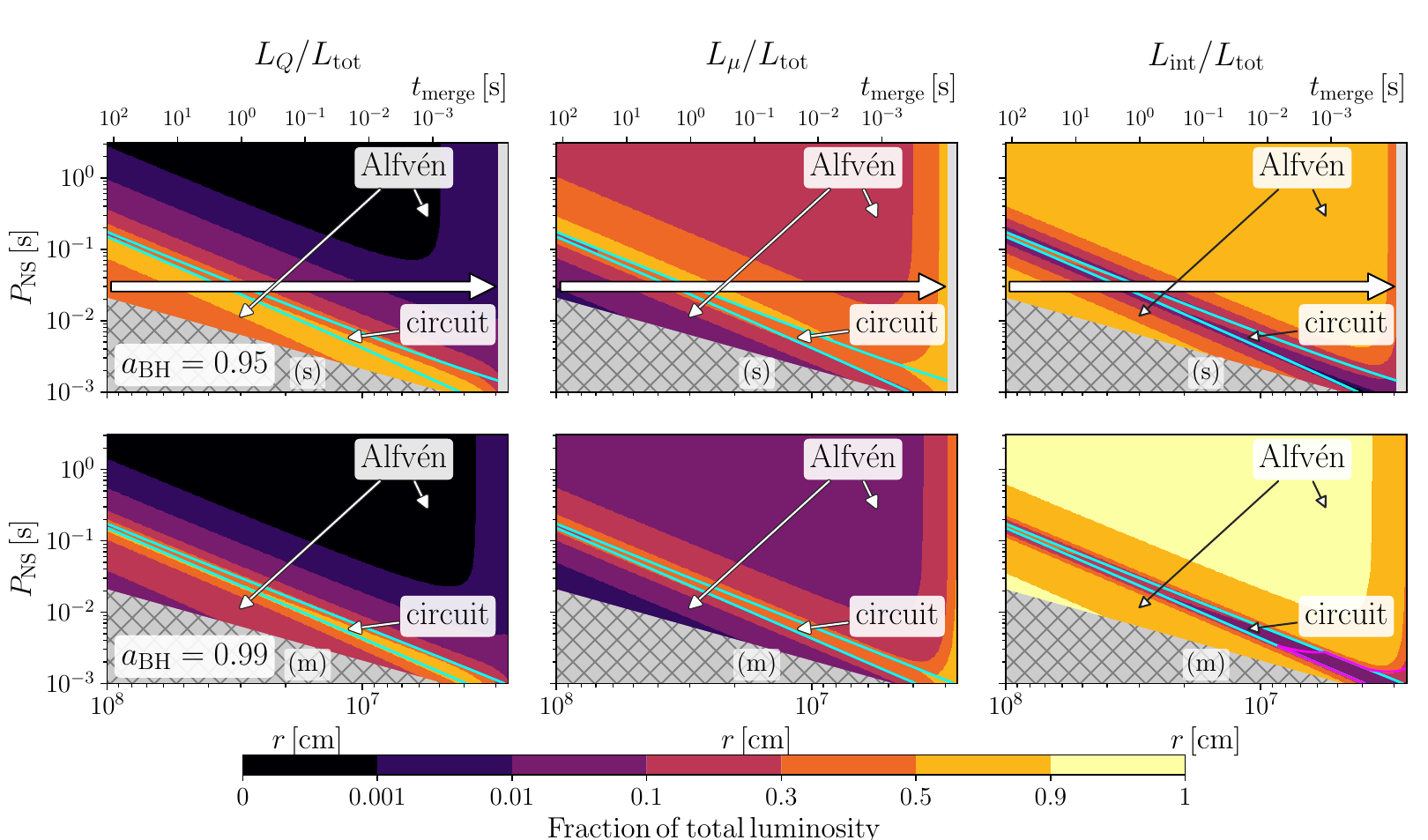}
    \caption{Fractional contributions to the total luminosity of a BH--NS binary as functions of the binary separation $r$ and the NS spin period. Adopted $B_{\rm NS}$ and $M_{\rm BH}$ are the same as in  Figs.~\ref{fig:Poynting_component} and \ref{fig:Poynting_sum}. The columns show the same luminosity fractions as in Fig.~\ref{fig:nsns_para}. The upper and lower rows correspond to $a_{\rm BH}=0.95$ and $0.99$, respectively. The upper row is in the star regime (s), while the bottom row is in the magnetospheric regime (m). The cyan curves separate the circuit and Alfv\'en-wing regimes, and the magenta curves represent the regime where reconnection contributes more than $0.1L_{\rm int}$. The hatched region indicates where the BH lies outside the light cylinder of the primary. The gray region in the upper row indicates separations smaller than the sum of the NS radius and the BH horizon radius.
    The hatched region indicates where the companion lies outside the light cylinder of the primary ($r>R_{\rm LC}$). Our estimates of the magnetic interaction luminosities are not applicable in this regime.
    The white arrow in the upper panel represents the orbital evolution in the right panel of Fig.~\ref{fig:Poynting_sum}.}
    \label{fig:bhns_para}
\end{figure*}

The right panel of Fig.~\ref{fig:Poynting_sum} shows the separation dependence of the total luminosity and its components in a BH--NS binary. Regarding magnetospheric interaction, Alfv\'en wings (star) occur over a wide range of $r$, and a steady circuit (star), the so-called black-hole battery, forms near corotation, $v_{\rm rel}\sim 0$. For BH--NS binaries, $v_{\rm rel}$ and $v_{\rm rel,eff}$ differ because of the BH spin contribution (Eq.~\ref{eq:vrel}), and the circuit power, proportional to $v_{\rm rel,eff}^2$, does not drop at the corotation.
Since the dimensionless spin parameter is smaller than 0.97 (see Sec.~\ref{sec:condition}), $R_{\rm m}$ is smaller than the horizon radius and magnetospheric interaction does not occur. In the BH--NS case, unlike the NS--NS case, the Poynting luminosity contribution is comparable to the interaction.

Figure~\ref{fig:bhns_para} shows the fraction of the total luminosity contributed by the charge, the magnetic dipole moment, and the interaction. 
In contrast to the NS--NS binaries, the Poynting luminosity can contribute more than half of the total luminosity in the BH--NS binaries, not only around the corotation but also just before the merger. 
In the top row, $a_{\rm BH}$ is smaller than 0.97, and interaction between the NS magnetic field and the BH itself (star cases in Tab.~\ref{tab:scenario}) contributes to $L_{\rm int}$. In the bottom row, $a_{\rm BH}$ is larger than 0.97, and magnetospheric interactions (mag. cases in Tab.~\ref{tab:scenario}) contribute to $L_{\rm int}$. 
The magnetic reconnection can also contribute more than 10\% of $L_{\rm int}$ (lower panel, magenta curve).

\section{Summary and Discussion} \label{sec:discussion}
In this paper, we comprehensively studied the mechanisms powering electromagnetic precursors of compact binary mergers. For the Poynting luminosity, we evaluated the contributions from the following components: the NS charge, the NS magnetic dipole moment, the Wald charge of the BH, and the associated BH magnetic dipole moment (Sec.~\ref{sec:ccbc}). 
Since our calculation incorporates terms through second order in $v/c$,
the Poynting luminosities include both the electric and magnetic dipole contributions considered in previous studies as well as additional terms.
For the BH and NS charge contributions, the electric dipole emission dominates the Poynting luminosities (Fig.~\ref{fig:Poynting_component}). For the magnetic dipole moments of the NS or BH, the $(11)$ component arising from the orbital motion of the magnetic dipole moment dominates at most of the parameters considered. For the BH, the $(00)$ component arising from the change in the Wald magnetic dipole moment 
can exceed the $(11)$ contribution at small separations (Fig.~\ref{fig:Poynting_component}). 

We have also comprehensively examined and classified the scenarios that can arise from the interaction between the primary magnetic field and the companion or its magnetosphere (Sec.~\ref{sec:unipolar}). The conditions for these energy dissipation scenarios, including DC circuits, Alfv\'en wings, flares, and magnetic reconnection are summarized in Table~\ref{tab:scenario}. Over most of the parameter space explored for NS--NS and BH--NS binaries, the interaction typically proceeds through Alfv\'en wings because condition (ii), $t_{\rm Alf}<t_{\rm slip}$, is satisfied only over a limited range of parameters (Eq.~\ref{eq:cond_t_val}, Figs~\ref{fig:nsns_para}, and \ref{fig:bhns_para}).

Comparing these luminosities, we find that for NS--NS binaries, the magnetospheric interaction dominates the total luminosity over a wide range of parameters, and a circuit can form or flares can occur near corotation (Sec.~\ref{sec:rnsns}; Fig.~\ref{fig:nsns_para}). For BH--NS binaries, the contribution from the Poynting luminosities can exceed the interaction luminosity not only near $v_{\rm rel}=0$ but also just before the NS surface reaches the BH horizon (Sec.~\ref{sec:rbhns}; Fig.~\ref{fig:bhns_para}).

Some of our estimated luminosity scalings agree with numerical simulations.
For an NS--NS binary with a weakly magnetized companion, our Alfv\'en-wing estimate gives $L\propto r^{-7}$, consistent with the early luminosity evolution found by \cite{PalLeh2013sup}. However, for two equally magnetized stars, they found $L\propto r^{p}$ with $p\simeq-3/2$--$-3$ before contact, shallower than our magnetospheric Alfv\'en-wing estimate of $p=-5$. 
\cite{SkiKal2025} suggest that the luminosity scales as $r^{-5.4}$ for the aligned case with $\lambda=1$ and $r^{-6.5}$--$r^{-6.9}$ for both the aligned and anti-aligned cases with $\lambda<10^{-2/3}$. For these cases, the Alfv\'en-wing luminosity scales as $r^{-5}$ (mag.) and $r^{-7}$ (star), respectively. These scalings are roughly consistent with their simulation.
In the NS--NS binaries with $v_{\rm rel}\propto r$, \cite{MosPhi2020} found a peak flare luminosity proportional to $r^{-3.5}$, with an exponent close to our estimates of $-3$ for the time-averaged flare luminosity.
For their fiducial binary, we estimate $t_{\rm Alf}/t_{\rm slip}\simeq0.38$, consistent with the occurrence of flares.
For two equally magnetized, nonspinning NSs with anti-aligned dipoles, \cite{MosPhi2022} found flares even though we estimate $t_{\rm Alf}/t_{\rm slip}\simeq1.1$, indicating that our timescale criterion gives only an approximate boundary for flaring.
Our moving-dipole luminosity also recovers the leading $r^{-7}$ scaling for a single orbiting NS studied by \cite{CarShi2020}.
For a nonspinning BH--NS binary with the NS dipole parallel to the orbital angular momentum, 
\cite{CarShi2021} found a steeper rise at small separations than in the single-NS case, with plasmoids carrying most of the outgoing Poynting flux. 
This reconnection is not explicitly modeled in this study.
Flares driven by an inclined NS dipole \citep[e.g.,][]{MosPhi2022,MosPhi2023} lie outside the scope of our classification.
\cite{MahBel2025} found that Kelvin--Helmholtz turbulence dissipates energy at the interface for parallel stellar dipoles.

For a given electromagnetic power, the specific luminosity of the precursor depends on the radiative efficiency and the emission spectrum.
If a fraction of the electromagnetic energy released during the inspiral is dissipated into an optically thick electron–positron plasma, an expanding fireball may form as a precursor. The resulting photospheric emission can peak in X-rays or gamma rays \citep{MetZiv2016,DorLev2016}. In the NS magnetic field, cyclotron resonant scattering may modify the observed spectrum, as in models of in magnetar bursts \citep[e.g.,][]{YamLyu2020,WadAsa2025}.
In NS--NS binaries, magnetospheric flares may produce X-ray bursts through Comptonization \citep{Bel2021_pre} and fast radio bursts through plasmoid mergers \citep{MosPhi2023_FRB,ParSpi2026} or through fast magnetosonic waves excited by orbital motion \citep{BenCer2026}. For plunging BH-NS systems, the brief Poynting flux may power fast radio bursts if a pulsar-like mechanism applies in the global magnetosphere generated by the merging systems \citep{Zha2016,Zha2019}.

\begin{acknowledgments}
We thank Janna Levin and Daniel D'Orazio for useful discussions.
This work is supported by JSPS KAKENHI Grant-in-Aid for Scientific Research 
No. JP25KJ0024 and No. JP25K17378 (T.W). 
T.W. acknowledges support from the Tohoku University Young Leaders Overseas Program.
ChatGPT (OpenAI) was used to assist with literature searches, cross-checking calculations, preparing figures, and suggesting wording and revisions for the manuscript.
\end{acknowledgments}

%
%
%

%
%
%
\appendix

\section{Derivation of Poynting luminosities}\label{sec:app_cal}
\subsection{Poynting luminosity from an orbiting charge}
The Poynting flux from a moving charge can be calculated from the spatial distribution of the electric current. In the Lorenz gauge, the vector potential $\vec{A}$ satisfies
\begin{equation}
 \Box\vec{A}=-\frac{4\pi}{c}\vec{J},
 \label{eq:maxwell}
\end{equation}
where $\vec{J}$ is the electric current density and $\Box=\nabla^2-c^{-2}\partial_t^2$. Using the retarded Green function, we obtain
\begin{equation}
 \vec{A}(\vec{x},t)
 =\frac{1}{c}\int d^3x'\,
 \frac{\vec{J}(\vec{x}',t-|\vec{x}-\vec{x}'|/c)}
      {|\vec{x}-\vec{x}'|},
\end{equation}
where $\vec{x}'$ and $\vec{x}$ are the positions of the source element and the observer, respectively, measured from the center of mass of the binary.

We calculate the Poynting flux at infinity. Let $D=|\vec{x}|$ be the distance from the center of mass to the observer, $\vec{d}=\vec{x}/D$ the unit vector toward the observer, and $t_{\rm ret}=t-D/c$ the retarded time at the center of mass. 
Taking $D\to\infty$ at fixed $t_{\rm ret}$ and $\vec{d}$, we use $|\vec{x}-\vec{x}'|=D-\vec{d}\cdot\vec{x}'+O(|\vec{x}'|^2/D)$. The part of the vector potential proportional to $D^{-1}$ is therefore
\begin{equation}
 \vec{A}^{\rm rad}(\vec{x},t)
 =\frac{1}{cD}\int d^3x'\,
 \vec{J}\left(\vec{x}',t_{\rm ret}
              +\frac{\vec{x}'\cdot\vec{d}}{c}\right).
 \label{eq:AandJ}
\end{equation}
We expand the current about $t_{\rm ret}$. For a source of size $L_{\rm source}$ varying on a timescale $T_{\rm source}$, the expansion parameter is $L_{\rm source}/(cT_{\rm source})$, which is of order $v/c$ for orbital motion with characteristic speed $v$. 
Taking the curl of Equation~(\ref{eq:AandJ}) and keeping terms through second order in $v/c$, we obtain
\begin{eqnarray}
 \vec{B}^{\rm rad}
 &\simeq& \frac{1}{c^2D}\int d^3x'\,
 \left[
 \dot{\vec{J}}
 +\frac{\vec{x}'\cdot\vec{d}}{c}\ddot{\vec{J}}
 +\frac{1}{2}\left(\frac{\vec{x}'\cdot\vec{d}}{c}\right)^2
 \dddot{\vec{J}}
 \right]\times\vec{d}.
 \label{eq:charge_Brad}
\end{eqnarray}
Here and below, overdots denote time derivatives, and all source quantities in the expanded fields are evaluated at $t_{\rm ret}$. 
At order $D^{-1}$, the spatial derivative acts only through $\vec{\nabla}t_{\rm ret}=-\vec{d}/c$. Derivatives of $D^{-1}$ or $\vec{d}$ give terms of order $D^{-2}$ in the field and does not carry Poynting flux to the infinity.

The first term of Eq.~(\ref{eq:charge_Brad}) represents the electric dipole component. For a localized source, the surface term vanishes, and charge conservation,
$\partial_t\rho+\vec{\nabla}'\cdot\vec{J}=0$, gives
\begin{equation}
 \dot{p}_i
 =\frac{d}{dt}\int d^3x'\,\rho x'_i
 =\int d^3x'\,J_i,
\end{equation}
where $\vec{p}$ is the electric dipole moment. Substituting this expression into Eq.~(\ref{eq:charge_Brad}), the leading radiation field is
\begin{equation}
 \vec{B}^{\rm rad(0)}
 =\frac{\ddot{\vec{p}}\times\vec{d}}{c^2D}.
\end{equation}

The second term of Eq.~(\ref{eq:charge_Brad}) contains the magnetic dipole and electric quadrupole components. We define
\begin{eqnarray}
 m_i &=& \frac{1}{2c}\int d^3x'\,\epsilon_{ijk}x'_jJ_k,
 \nonumber\\
 S_{ij} &=& \int d^3x'\,\rho x'_i x'_j .
\end{eqnarray}
Here $\vec{m}$ is the magnetic dipole moment, and the traceless part of $S_{ij}$ gives the electric quadrupole moment. Splitting $\int d^3x'\,x'_lJ_j$ into its symmetric and antisymmetric parts and using charge conservation, we obtain
\begin{equation}
 \int d^3x'\,x'_lJ_j
 =\frac{1}{2}\dot{S}_{lj}+c\epsilon_{ljn}m_n .
\end{equation}
Substituting this expression into Eq.~(\ref{eq:charge_Brad}) gives
\begin{equation}
 B_i^{\rm rad(1)}
 =\frac{\epsilon_{ijk}d_k}{c^2D}
 \left[
   (\ddot{\vec{m}}\times\vec{d})_j
   +\frac{d_l}{2c}\dddot{S}_{lj}
 \right].
\end{equation}

To calculate the Poynting flux through the order of $|\vec{B}^{\rm rad(1)}|^2$ contributes, at which the magnetic dipole radiation appears, we also need the third term of Eq.~(\ref{eq:charge_Brad}). Its cross term with the leading electric dipole field contributes at the same order. For simplicity,
we define
\begin{equation}
 U_{lmj}=\int d^3x'\,x'_lx'_mJ_j .
\end{equation}
Using this notation, the second-order field is
\begin{equation}
 B_i^{\rm rad(2)}
 =\frac{\epsilon_{ijk}d_kd_ld_m}{2c^4D}\dddot{U}_{lmj}.
\end{equation}
This field contains the electric octupole, the magnetic quadrupole,
and a higher-order correction to the electric dipole.

Through second order in $v/c$, the radial Poynting flux is
\begin{eqnarray}
 S^{\rm rad}
 &\simeq&\frac{c}{4\pi}\left[
 |\vec{B}^{\rm rad(0)}|^2
 +2\vec{B}^{\rm rad(0)}\cdot\vec{B}^{\rm rad(1)}
 +|\vec{B}^{\rm rad(1)}|^2
 +2\vec{B}^{\rm rad(0)}\cdot\vec{B}^{\rm rad(2)}
 \right].
\end{eqnarray}
The term $\vec{B}^{\rm rad(0)}\cdot\vec{B}^{\rm rad(1)}$ vanishes after integration over the full solid angle because it is odd under $\vec{d}\to-\vec{d}$. The total radiated power, 
$L^Q=D^2\int S^{\rm rad}\,d\Omega$, is therefore
\begin{eqnarray}
L^{Q}&=&L_{\rm ED}^{Q}+L_{\rm global\, MD}^{Q}+L_{(11,{\rm rem})}^{Q}+L_{(02)}^{Q}
 +O\left[(v/c)^7\right],
 \label{eq:charge_LQ}
\end{eqnarray}
where
\begin{eqnarray}
L^Q_{\rm ED}
&=& 
\int d\Omega 
\frac{cD^2}{4\pi}
 |\vec{B}^{\rm rad(0)}|^2
 =
\frac{2}{3c^3}|\ddot{\vec{p}}|^2,
\label{eq:app_Lqed}\\
L^Q_{\rm global\, MD}
&=&\frac{2}{3c^3}|\ddot{\vec{m}}|^2,\\
L^Q_{(11,{\rm rem})}
&=&
\int d\Omega 
\frac{cD^2}{4\pi}
 |\vec{B}^{\rm rad(1)}|^2-L^Q_{\rm global\, MD}
 =
 \frac{1}{20c^5}
 \left[\dddot{S}_{ij}\dddot{S}_{ij}
       -\frac{1}{3}(\dddot{S}_{ii})^2\right], \\
L^Q_{(02)}
&=&
\int d\Omega
\frac{cD^2}{4\pi}
 (2\vec{B}^{\rm rad(0)}\cdot\vec{B}^{\rm rad(2)})
 =
 \frac{2}{15c^5}\ddot{p}_k
 \left(2\dddot{U}_{iik}-\dddot{U}_{kii}\right).
 \label{eq:app_Lq02}
\end{eqnarray}
All terms of odd order in $v/c$ vanish in the angular integration. 
The first term is the electric dipole radiation discussed in \cite{Zha2019,Dai2019}. The second term is the magnetic dipole radiation from the orbital current considered in \cite{Zha2016,Zha2019,Dai2019}. The third term is the electric quadrupole radiation. The fourth is the cross term of $\vec{B}^{\rm rad(2)}$ and $\vec{B}^{\rm rad(0)}$.
The third and fourth terms enter at the same formal order in $v/c$ as the magnetic dipole term and were omitted in those estimates.

For a point particle with a charge $Q$, the charge and current densities are
\begin{eqnarray}
 \rho(\vec{x}',t)
 &=&Q\,\delta^{(3)}[\vec{x}'-\vec{r}(t)], \nonumber\\
 \vec{J}(\vec{x}',t)
 &=&Q\vec{v}(t)\,\delta^{(3)}[\vec{x}'-\vec{r}(t)],
\end{eqnarray}
where $\vec{r}$ is the particle position measured from the center of
mass and $\vec{v}=\dot{\vec{r}}$. The moments entering
Eq.~(\ref{eq:charge_LQ}) are then
\begin{eqnarray}
 \vec{p} &=& Q\vec{r}, \qquad
 \vec{m} = \frac{Q}{2c}\vec{r}\times\vec{v}, \nonumber\\
 S_{ij} &=& Qr_i r_j, \qquad
 U_{lmj} = Qr_l r_m v_j .
\end{eqnarray}
Substituting orbital motion, we obtain Eqs.~(\ref{eq:Lqed})--(\ref{eq:Lqedq}) and Eqs.~(\ref{eq:Lqed_b})--(\ref{eq:Lqedq_b}).
At leading order, the electric dipole radiation in Eq.~(\ref{eq:Lqed}) has the same scaling as the oreder-of-magnitude estimate in Eq.~(\ref{eq:LQNS0}). For the magnetic dipole radiation in Eq.~(\ref{eq:Lqmd}), the orbital magnetic dipole moment $\mu_{\rm orb}\sim Qr\beta_i$ varies on the orbital decay timescale $t_{\rm gw}$, and the luminosity is proportional to $\ddot{\mu}_{\rm orb}^2\sim(Qr\beta_i/t_{\rm gw}^2)^2$.
$L_{\rm (11,rem)}$ in Eq.~(\ref{eq:Lqeq}) originates from the third derivative of the electric quadrupole moment of order $Qr_i^2$, resulting in $(Qr_i^2\Omega^3)^2\sim (Qr_i)^2\Omega^4(r_i\Omega)^2$. The factor $\beta_i^2$ in $L_{\rm (02)}$ (Eq.~\ref{eq:Lqedq}) arises because the second-order retardation correction to the electric dipole radiation field scales as $\beta_i^2B^{\rm rad(0)}$ in the $v/c$ expansion.

\subsection{Poynting luminosity from an orbiting magnetic dipole moment}
%
The Poynting flux from a moving magnetic dipole can be derived following the same procedure as for a moving charge. For a point magnetic dipole at position $\vec{r}(t)$, the current density is
\begin{equation}
 \vec{J}(\vec{x}',t)
 =c\vec{\nabla}'\times\vec{M}(\vec{x}',t)
 +\frac{\partial\vec{P}(\vec{x}',t)}{\partial t},
\end{equation}
where the magnetization and polarization are
\begin{eqnarray}
 \vec{M}(\vec{x}',t)
 &=&\vec{\mu}(t)\,\delta^{(3)}[\vec{x}'-\vec{r}(t)],
 \nonumber\\
 \vec{P}(\vec{x}',t)
 &=&\vec{p}(t)\,\delta^{(3)}[\vec{x}'-\vec{r}(t)], \qquad
 \vec{p}=\frac{\vec{v}}{c}\times\vec{\mu}.
\end{eqnarray}
Here $\vec{r}$ is measured from the center of mass of the binary, $\vec{v}=\dot{\vec{r}}$, and $\vec{\mu}$ is the magnetic dipole moment in this frame.

Substituting this current density into Eq.~(\ref{eq:AandJ}) and taking the curl, we obtain the radiation magnetic field
\begin{equation}
 \vec{B}^{\rm rad}
 =\frac{1}{c^2D}\vec{d}\times
 \frac{\partial^2}{\partial t_{\rm ret}^2}
 \left[
 \frac{\vec{d}\times\vec{\mu}(t')-\vec{p}(t')}
      {1-\vec{d}\cdot\vec{v}(t')/c}
 \right].
 \label{eq:Brad_mu}
\end{equation}
As in Eq.~(A3) of \cite{IokTan2000}, the source quantities inside the brackets are evaluated at the emission time $t'$, not at the retaded time of the center-of-mass frame. In the far zone, this time satisfies
\begin{equation}
 t'=t_{\rm ret}+\tau(t'), \qquad
 \tau(t)=\frac{\vec{d}\cdot\vec{r}(t)}{c},
\end{equation}
where $t_{\rm ret}=t_{\rm obs}-D/c$ is the retarded time defined with respect to the center of mass. At fixed $t_{\rm ret}$, the emission time $t'$ depends on the observation direction $\vec{d}$. We expand the source quantities in $t_{\rm ret}$ before integrating over the solid angle.
Iterating this procedure for $t'$ gives $t'=t_{\rm ret}+\tau+\tau\dot{\tau}+O(c^{-3})$, where the right-hand side are evaluated at $t_{\rm ret}$. For a source quantity $f(t')$, which represents the $i$ component of $\vec{d}\times\vec{\mu}(t')-\vec{p}(t')$, expanding both the numerator and the denominator of Eq.~(\ref{eq:Brad_mu}) gives
\begin{equation}
 \frac{f(t')}{1-\dot{\tau}(t')}
 =\left[f+(\tau f)^{(1)}+\frac{1}{2}(\tau^2 f)^{(2)}\right]_{t_{\rm ret}}
 +O(c^{-3}).
\end{equation}
Here $(\,)^{(n)}$ denotes the $n$-th derivative of the entire quantity in parentheses with respect to $t_{\rm ret}$ at fixed $\vec{d}$. Keeping terms through second order in the source motion, we obtain
$\vec{B}^{\rm rad}\simeq \vec{B}^{\rm rad(0)}+\vec{B}^{\rm rad(1)}+\vec{B}^{\rm rad(2)}$,
where
\begin{eqnarray}
 \vec{B}^{\rm rad(0)}
 &=&\frac{1}{c^2D}\vec{d}\times
       (\vec{d}\times\ddot{\vec{\mu}}),\\
 \vec{B}^{\rm rad(1)}
 &=&\frac{1}{c^2D}\vec{d}\times
 \left[\vec{d}\times(\tau\vec{\mu})^{(3)}
       -\ddot{\vec{p}}\right],\\
 \vec{B}^{\rm rad(2)}
 &=&\frac{1}{c^2D}\vec{d}\times
 \left[\frac{1}{2}\vec{d}\times(\tau^2\vec{\mu})^{(4)}
       -(\tau\vec{p})^{(3)}\right].
\end{eqnarray}
Both $\tau$ and the induced electric dipole moment $\vec{p}$ carry one power of $1/c$ in this expansion.

The total radiated power is obtained by integrating the radial Poynting flux over the full solid angle at fixed $t_{\rm ret}$,
\begin{equation}
 L^\mu=\frac{cD^2}{4\pi}\int d\Omega\,|\vec{B}^{\rm rad}|^2.
\end{equation}
The cross term between $\vec{B}^{\rm rad(0)}$ and $\vec{B}^{\rm rad(1)}$ vanishes because it is odd under $\vec{d}\to-\vec{d}$. The same parity argument applies to all terms of odd order in the source-motion expansion. Thus,
\begin{equation}
 L^\mu=L^\mu_{(00)}+L^\mu_{(11)}+L^\mu_{(02)} +O\left[(v/c)^7\right],
\end{equation}
where $L_{(00)}$ and $L_{(11)}$ come from
$|\vec{B}^{\rm rad(0)}|^2$ and $|\vec{B}^{\rm rad(1)}|^2$,
respectively, and $L_{(02)}$ comes from
$2\vec{B}^{\rm rad(0)}\cdot\vec{B}^{\rm rad(2)}$.

We assume that the direction of the magnetic dipole moment is fixed and parallel with the orbital angular momentum. Writing $\vec{\mu}(t)=\mu(t)\hat{\vec{L}}$, where $\hat{\vec{L}}$ is the unit vector along the orbital angular momentum, we have
$\vec{r}\cdot\hat{\vec{L}}=\vec{v}\cdot\hat{\vec{L}}=0$. Performing the angular integration, we obtain
\begin{eqnarray}
 L_{(00)}^\mu
 &=&
\int d\Omega 
\frac{cD^2}{4\pi}
 |\vec{B}^{\rm rad(0)}|^2
 =
 \frac{2}{3c^3}\ddot{\mu}^{\,2},
 \label{eq:app_Lmu00}\\
 L_{(11)}^\mu
 &=&
\int d\Omega 
\frac{cD^2}{4\pi}
 |\vec{B}^{\rm rad(1)}|^2
 =
 \frac{1}{15c^5}\bigg[
 4\left|(\mu\vec{r})^{(3)}\right|^2
 +10\left|(\mu\vec{v})^{(2)}\right|^2
 -10(\mu\vec{r})^{(3)}\cdot(\mu\vec{v})^{(2)}
 \bigg],\\
 L_{(02)}^\mu
 &=&
\int d\Omega
\frac{cD^2}{4\pi}
 (2\vec{B}^{\rm rad(0)}\cdot\vec{B}^{\rm rad(2)})
 =
 \frac{\ddot{\mu}}{15c^5}
 \left[4(\mu r^2)^{(4)}
       -10(\mu\,\vec{r}\cdot\vec{v})^{(3)}\right],
\label{eq:app_Lmu02}
\end{eqnarray}
where $r=|\vec{r}|$. For a constant magnetic dipole moment, only $L_{(11)}$ contributes at this order. It reduces to $4\mu^2|\dot{\vec{a}}|^2/(15c^5)$, where $\vec{a}=\dot{\vec{v}}$, in agreement with Eq.~(A6) of \cite{IokTan2000} for this orientation. By substituting the orbital relations into these expressions, we obtain the Poynting luminosities presented in Eqs.~(\ref{eq:Lm00})-(\ref{eq:Lm02}) and Eqs.~(\ref{eq:Lm00_b})-(\ref{eq:Lm02_b}).
For an NS, the leading term in Eq.~(\ref{eq:Lm11}) is proportional to $\beta_i^2\mu_i^2\Omega^4$ and not the same as the luminosity in Eq.~(\ref{eq:LmuNS0}) because the magnetic dipole moment $\mu_i$ is constant. The electric dipole moment induced by the orbital motion of the NS, $\sim \beta_i\mu_i$, varies on the orbital timescale, resulting in a luminosity of $L\sim (\beta_i\mu_i\Omega^2)^2/c^3$.
For a BH, the magnetic dipole moment itself varies on the orbital decay timescale, resulting in a luminosity of $\sim (\mu_{\rm W,BH}/t_{\rm gw}^2)^2/c^3$ (Eq.~\ref{eq:Lm00_b}). $L^{\mu,\rm BH}_{(02)}$ arises from the cross term between the zeroth-order and second-order fields. The zeroth-order field is proportional to $\mu_{\rm W,BH}/t_{\rm gw}^2$, and the second-order field contains a retardation correction proportional to $\mu_{\rm W,BH}r_i^2/t_{\rm gw}^4$.
After angular integration, the orbital position and velocity appear in the cross term only through $r_i^2$ and $\vec{r}\cdot\vec{v}=r_i\dot{r}_i$, both of which vary on the orbital decay timescale (Eq.~\ref{eq:app_Lmu02}).

\bibliography{cite}{}
\bibliographystyle{aasjournalv7}
\end{document}